\documentclass[10pt, nolongbibliography,groupedaddress,showpacs,showkeys,amsmath,amssymb,eqsecnum,aps,prd,nofootinbib]{revtex4-2}
\usepackage[colorlinks, allcolors=Blue]{hyperref}

\usepackage{microtype}
\usepackage[varbb, varvw]{newtx}

\usepackage{booktabs}
\usepackage{tensor, mathtools, bm} 

\usepackage{epsfig,orcidlink}
\usepackage[caption=false]{subfig}
\usepackage[dvipsnames]{xcolor}
\usepackage{graphicx}

\begin{document}
\title{Screened massive expansion of Yang--Mills theory in first-order form} 

\begin{abstract}
Yang--Mills theory has long served as a laboratory for exploring gravity. In its first-order formulation, this analogy becomes particularly structural: in both theories, the introduction of an auxiliary field reduces all self-interactions to a single momentum-independent cubic vertex.
Here, we consider Yang--Mills theory, whose infrared behavior is known from lattice simulations, to test in this formulation the screened massive expansion, a nonperturbative approach that uses only perturbative tools.
First, we show that renormalizing the gauge field, the ghosts and the coupling as in the second-order theory makes all Green's functions of the gauge field finite to all orders, while the auxiliary field needs no renormalization.
In the screened massive expansion at one loop order, the divergent mass terms cancel, so that no mass counterterm is needed, and the gluon propagator is finite and nonzero at zero momentum, a behavior usually interpreted as the dynamical generation of a gluon mass.
Moreover, we show that graphs with external auxiliary-field legs do not contribute to this screened mass, to all orders.
With the mass scale $m$ fixed by the lattice data for $\mathrm{SU}(3)$, the gluon and ghost dressing functions are well reproduced.
This allows us to compute, without further parameters, the Taylor coupling and the Schwinger function, both in agreement with the lattice in the infrared.
The latter shows that the gluon propagator violates reflection positivity, changing sign at $t\approx1.2$~fm.
Although the mass parameter $m$ differs considerably between the first- and second-order formulations, the gauge-independent poles of the gluon propagator remain close.
\end{abstract}

\author{S. Martins-Filho\orcidlink{0000-0003-4195-2713}}
\email{s.martins-filho@unesp.br}
\affiliation{Instituto de F\'{\i}sica Te\'orica, Universidade Estadual Paulista (UNESP), Rua Dr.\ Bento Teobaldo Ferraz 271 - Bloco II, 01140-070 S\~ao Paulo, SP, Brazil}

\author{G. Krein\orcidlink{0000-0003-1713-8578}}
\email{gastao.krein@unesp.br}
\affiliation{Instituto de F\'{\i}sica Te\'orica, Universidade Estadual Paulista (UNESP), Rua Dr.\ Bento Teobaldo Ferraz 271 - Bloco II, 01140-070 S\~ao Paulo, SP, Brazil}

\date{\today}

\maketitle

\section{Introduction}\label{sec:intro}

Since Feynman's work on the quantization of gravity~\cite{Feynman:1963ax,Feynman:1972mu}, Yang--Mills theory has served as a laboratory for gravity, in which methods are developed first and then applied to the gravitational field.\footnote{Following a suggestion of Gell-Mann, Feynman noted that the Yang--Mills theory ``also is a nonlinear theory with a gauge group and might show the same difficulties, and yet be easier to handle algebraically,'' so that ``all the work was done first with the Yang-Mills theory and then the corresponding expressions for gravitation were worked out''~\cite[p.~378]{Feynman:1972mu}.} 
This connection is even stronger in the first-order formulation of these theories~\cite{Okubo:1979gt, niederle:1983}, where a natural parallel appears once auxiliary fields are introduced. In the first-order form of the Einstein--Hilbert theory, where the Goldberg metric density $\sqrt{-g}g^{\mu\nu}$~\cite{Goldberg:1958zz} and the affine connection $\Gamma^{\lambda}_{\mu\nu}$ are treated as independent fields, the infinite series of vertices of the second-order theory is replaced by a single cubic vertex~\cite{buchbinder:1983a, *buchbinder:1985, Brandt:2020vre, Brandt:2025lkd, Martins-Filho:2026qmk}. Similarly, in Yang--Mills theory the field strength $F^{a}_{\mu\nu}$ and the gauge field $A^{a}_{\mu}$ can be treated as independent fields, and the three- and four-gluon vertices are then reduced to a single cubic vertex $FAA$, which does not depend on the momentum~\cite{McKeon:1994ds, McKeon:2020lqp}.
Hence, Yang--Mills theory, whose infrared behavior is known from lattice simulations, is a convenient testing ground for methods in first-order form that go beyond ordinary perturbation theory, as required in its strongly coupled infrared regime, and that may later be applied to gravity.

In particular, these simulations show that the Landau-gauge gluon propagator saturates at a finite value in the deep infrared~\cite{Bogolubsky:2009dc}, a behavior commonly interpreted as the dynamical generation of a gluon mass~\cite{Cornwall:1981zr,Aguilar:2015bud,Ferreira:2023fva}. The gluon behaves as if it were massive, although the Lagrangian contains no mass term, and its propagator violates reflection positivity, a sign that the gluon is not a physical asymptotic state~\cite{Cucchieri:2004mf,Dudal:2013yva}. Several analytic approaches describe this behavior. In the Refined Gribov--Zwanziger framework~\cite{Gribov:1977wm,Zwanziger:1989mf,Dudal:2008sp}, the Gribov copies and the dimension-two condensates are taken into account by a local and renormalizable action, which also allows a perturbative calculation of the propagators~\cite{deBrito:2024ffa}. Perturbative approaches based on the Curci--Ferrari model~\cite{Curci:1976bt}, where a gluon mass term is added to the Lagrangian, have also been successful in describing the lattice propagators~\cite{Tissier:2010ts,Tissier:2011ey,Gracey:2019xom,reinosa2024,Oribe:2025ezp,vanEgmond:2026eja}. The same behavior can be captured without changing the Lagrangian, provided the perturbative expansion is reorganized. This is the idea of optimized perturbation theory~\cite{yukalov1976,*yukalov2019,Gandhi:1990yj,Gandhi:1992xd,Krein:1997gt,Stevenson:1981vj,Kneur:2010ss,Krein:2013iaj,Kneur:2021dfo,Camara:2025zmb}, realized for Yang--Mills theory by the screened massive expansion (SME), introduced by Siringo~\cite{Siringo:2015wtx,Siringo:2016jrc,Siringo:2017svp} and further developed with Comitini~\cite{Siringo:2018uho,Siringo:2019qwx,Siringo:2021fxo,Comitini:2021kxj,Comitini:2024xjh}.

The SME rests on a simple observation: adding a transverse gluon mass term to the free Lagrangian and subtracting it from the interaction leaves the theory, and its Becchi--Rouet--Stora--Tyutin (BRST) symmetry~\cite{Becchi:1975nq,Tyutin:1975qk}, exactly unchanged, while the perturbative series is expanded around a massive propagator. At one loop, this already reproduces the lattice gluon and ghost propagators of the Landau gauge~\cite{Siringo:2015wtx}. Since the Lagrangian is unchanged, physical quantities are gauge independent, by the Kallosh--DeWitt theorem~\cite{DeWitt:1967uc,Kallosh:1974yh,Frenkel:2026neg} and the Nielsen identities~\cite{Nielsen:1975fs, Siringo:2019qwx,Siringo:2022nok}. 

In the SME, the mass insertions are vertices of order $g^{0}$, so the expansion is organized by the number of vertices rather than by powers of the coupling. The perturbative series is thus a double expansion, in the number of loops and in the number of insertions, and beyond one loop the number of graphs grows quickly. Part of this complexity comes from the interactions themselves: in the usual formulation there are two gluon self-interactions, a cubic vertex that depends on the momenta and a quartic one, and each new insertion multiplies the graphs built from both. It is therefore natural to use the first-order formulation~\cite{Okubo:1979gt,McKeon:1994ds,Frenkel:2017xvm,McKeon:2020lqp,Brandt:2015nxa}, in which all interactions are given by the vertex $FAA$. The derivatives are moved into the bilinear term, where $F_{\mu\nu}^{a}$ mixes with the gauge field $A_{\mu}^{a}$ and gives rise to the propagators $\langle FA\rangle$ and $\langle FF\rangle$. The price is a larger number of graphs. In exchange, each of them is simpler.

In the first-order action both fields appear at most quadratically, so either one can be integrated out exactly. Integrating out $F^a_{\mu\nu}$ gives back the usual second-order theory, and the two formulations are therefore equivalent at the quantum level~\cite{McKeon:2020lqp, Lavrov:2021pqh}; they differ only in how perturbation theory is organized~\cite{McKeon:1994ds}. Integrating out $A^a_\mu$ instead gives a gauge-invariant effective action for the field strength alone~\cite{Halpern:1977fw,*Halpern:1978fg,Schaden:1989pz}, whose vacuum is a condensate of gauge bosons~\cite{Reinhardt:1992tx,Reinhardt:1996eg}. Auxiliary fields have also been used to remove the three- and four-gluon interactions, so that the condensation of gluon pairs gives the gluons a mass~\cite{Kondo:2003sy}, and the first-order form has served as the starting point for the Dyson--Schwinger equations of the propagators in the Coulomb gauge~\cite{Watson:2006yq}.

In these works, the infrared behavior is obtained by nonperturbative means, such as the Dyson--Schwinger equations or the study of condensates. 
The SME, in contrast, describes these nonperturbative effects with perturbative tools only, by reorganizing the expansion, and its first-order form has not been studied.
Since the first-order formulation simplifies the graphs that the SME produces, it is natural to ask whether the expansion remains consistent in this form, and whether it still describes the infrared behavior found on the lattice.

In first-order form, consistency is not automatic, for two reasons. The first is renormalization. The auxiliary field $F^a_{\mu\nu}$ mixes with the gauge field $A^a_\mu$, so a divergence in one sector may require a counterterm in the other, and it is not clear in advance which fields must be renormalized. In Ref.~\cite{Frenkel:2017xvm} this difficulty was handled by a non-linear redefinition of the auxiliary field. The second reason concerns the mass terms. In the SME, divergences proportional to the mass appear and must cancel without a mass counterterm. In the first-order theory, the screening enters not only the gauge-field propagator but also $\langle FA\rangle$ and $\langle FF\rangle$, so the mechanism that ensures this cancellation in the second-order theory might fail.

In this paper we find that neither difficulty arises. 
We first show that the Green's functions of the gauge field are made finite to all orders by counterterms restricted to the structures already present in the Lagrangian: it suffices to renormalize the gauge field, the ghosts and the coupling as in the second-order theory, while the auxiliary field needs no renormalization.
The procedure is consistent with the BRST symmetry, since the Slavnov--Taylor identities are satisfied to all orders. We then show that, in the SME at one loop, the divergent mass terms cancel between each graph and its crossed counterpart, by the same mechanism as in the second-order theory~\cite{Siringo:2015wtx}, so that no mass counterterm is needed.

As in the second-order formulation, the tree-level mass term cancels exactly, and the gluon propagator $\Delta(p^{2})$ remains finite at zero momentum because the loop corrections generate a non-vanishing $\Delta^{-1}(0)$. The mass parameter $m$ is not fixed by the expansion, and we determine it, together with the scaling constants, from the lattice data for the gluon and ghost dressing functions. 
With these parameters fixed, the Taylor coupling follows without further fitting and agrees with the lattice data up to $q\approx1.5$~GeV. The Schwinger function shows that the gluon propagator violates reflection positivity. Fitted to the gluon propagator of the lattice~\cite{Duarte:2016iko} on which the Schwinger function is available~\cite{Silva:2013foa}, it changes sign at $t\approx 1.2$~fm, in agreement with the lattice.

The reorganization of perturbation theory in first-order form also brings to light a notable feature: the graphs with external auxiliary-field legs do not generate a gluon mass.
We show that Lorentz covariance forces the mixing between the auxiliary field and the gauge field to be proportional to the momentum, so it vanishes at zero momentum, and these graphs do not contribute to $\Delta^{-1}(0)$, to any order of the expansion. An entire class of graphs can therefore be discarded when computing the gluon propagator at zero momentum.

We also note that the lowest-order approximation of the SME, which keeps the one-loop graphs with up to three vertices (the \emph{minimal approximation}), contains different graphs in the two formulations, since the first-order theory has no quartic vertex. 
Remarkably, in first-order form it coincides with the screened Dyson--Schwinger expansion of Ref.~\cite{Siringo:2022hmf}. 
As a consequence, the mass parameter $m$ takes different values in the two formulations of Yang--Mills, but the gauge-independent poles of the gluon propagator remain close.

The paper is organized as follows. In Sec.~\ref{sec:renorm} we show that the Green's functions of the gauge field are made finite to all orders by multiplicative renormalization, consistently with the Slavnov--Taylor identities. In Sec.~\ref{sec:sme-soym} we review the SME in the second-order formulation, and in Sec.~\ref{sec:screened} we construct its first-order counterpart. In Sec.~\ref{sec:scaling} we derive the dressing functions and compare them with the lattice data, and we also consider the Taylor coupling and the Schwinger function. Section~\ref{sec:discussion} contains our discussion, and details of the calculation are given in the Appendices.

\section{Renormalization of the first-order Yang--Mills theory} \label{sec:renorm}

Here we present an alternative renormalization procedure for the first-order formulation of Yang--Mills theory. We use dimensional regularization in $4-2\epsilon$ dimensions, the $\overline{\mathrm{MS}}$ scheme, and a linear covariant gauge with gauge parameter $\xi$. 
The procedure is based on the quantum equivalence of the first- and second-order formulations.
In Ref.~\cite{Frenkel:2017xvm}, the 1PI Green's functions of both fields, the gauge field $A_\mu^a$ and the auxiliary field ${{F}}_{\mu\nu}^a$, are renormalized. In our approach, we only require that the Green's functions of the gauge field $A_{\mu}^{a}$ are finite.

\subsection{First-order Yang--Mills theory}
The first-order Yang--Mills Lagrangian in a linear covariant gauge reads
\begin{equation}\label{eq:lagYM1-main}
    \mathcal{L}^{(1)} = \frac{1}{4} F^{a\mu\nu} F^{a}_{\mu\nu} - \frac{1}{2} F^{a\mu\nu} \left(\partial_{\mu} A^{a}_{\nu} - \partial_{\nu} A^{a}_{\mu} + g f^{abc} A^{b}_{\mu} A^{c}_{\nu}\right) - \frac{1}{2\xi}(\partial_\mu A^{a\mu})^2 + \partial^\mu\bar c^a D_\mu^{ab}(A)\, c^b,
\end{equation}
where $\xi$ is the gauge-fixing parameter and $\bar{c}^a$, $c^a$ are the Faddeev--Popov ghost fields~\cite{Faddeev:1967fc}.
Without the gauge-fixing and ghost terms, $\mathcal{L}^{(1)}$ is invariant under the infinitesimal gauge transformations
\begin{equation}\label{eq:infgaugetransform1YM-main}
    \delta_{\zeta} A_{\mu}^{a} = D_{\mu}^{ab} \zeta^{b}, \qquad \delta_{\zeta} F_{\mu\nu}^{a} = g f^{abc} F_{\mu\nu}^{b} \zeta^{c},
\end{equation}
where $\zeta^a(x)$ is an infinitesimal gauge function. These are the $\mathrm{SU}(N)$ gauge transformations extended to the first-order formulation.
The full Lagrangian~\eqref{eq:lagYM1-main} is invariant under the BRST transformations, which follow by replacing the
infinitesimal parameter $\zeta^a$ with $c^a\lambda$, where $\lambda$ is a
constant Grassmann parameter,
\begin{equation}\label{eq:BRSTvar}
    sA_\mu^a = D_\mu^{ab}c^b, \qquad s{{F}}_{\mu\nu}^a = gf^{abc}{{F}}_{\mu\nu}^b c^c, \qquad sc^a = -\frac{g}{2}f^{abc}c^bc^c, \qquad s\bar c^a = \frac{1}{\xi}\partial^\mu A_\mu^a.
\end{equation}

Since $\mathcal{L}^{(1)}$ is quadratic in ${{F}}_{\mu\nu}^a$,
the path integral over the auxiliary field can be carried out exactly,
which reduces the theory to the usual second-order Yang--Mills Lagrangian
for $A_\mu^a$ alone. This is the well-known quantum equivalence of the two formulations~\cite{McKeon:2020lqp, Lavrov:2021pqh}. Consequently, every Green's function with only external $A_\mu^a$ legs coincides, order by order in
perturbation theory, with the corresponding second-order result.

\subsection{One-loop divergences}
\begin{figure*}[t]
\includegraphics[width=0.7\textwidth]{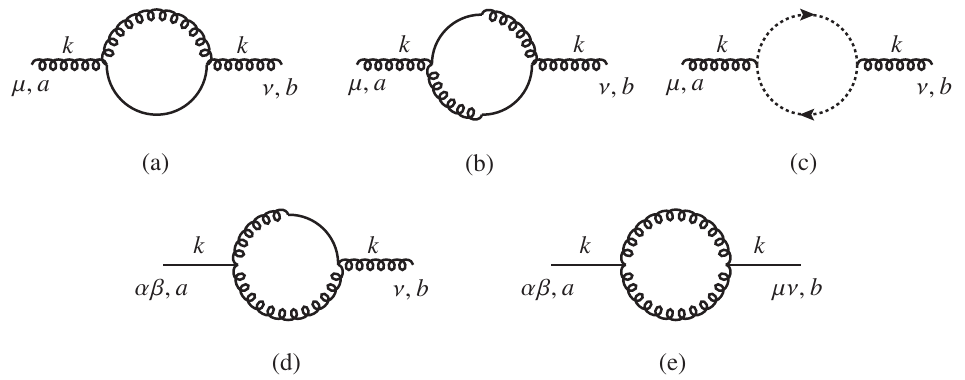}
\caption{Diagrams that contribute to the self-energy of the gauge field $A_\mu^a$ in the first-order formulation of Yang--Mills theory [(a)--(c)]. The two-point contributions for the auxiliary field are also shown: ${{F}}A$ self-energy (d) and ${{F}}{{F}}$ self-energy (e). The field $A$ is denoted by curly lines, while the auxiliary field ${{F}}$ and the ghost fields $\bar{c}$, $c$ are represented by solid and dotted lines, respectively.}\label{fig:AAdiv}
\end{figure*}
\begin{figure*}[t]
    \centering
    \includegraphics[width=0.85\textwidth]{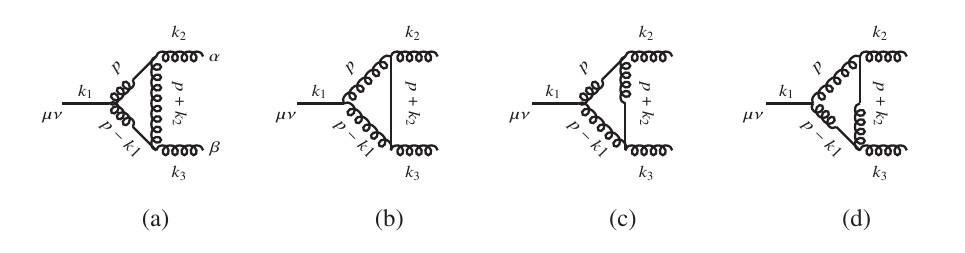}
    \caption{One-loop contributions [(a)--(d)] to the 1PI Green's function ${{F}}AA$.}\label{fig:FAA1loop}
    \includegraphics[width=0.9\textwidth]{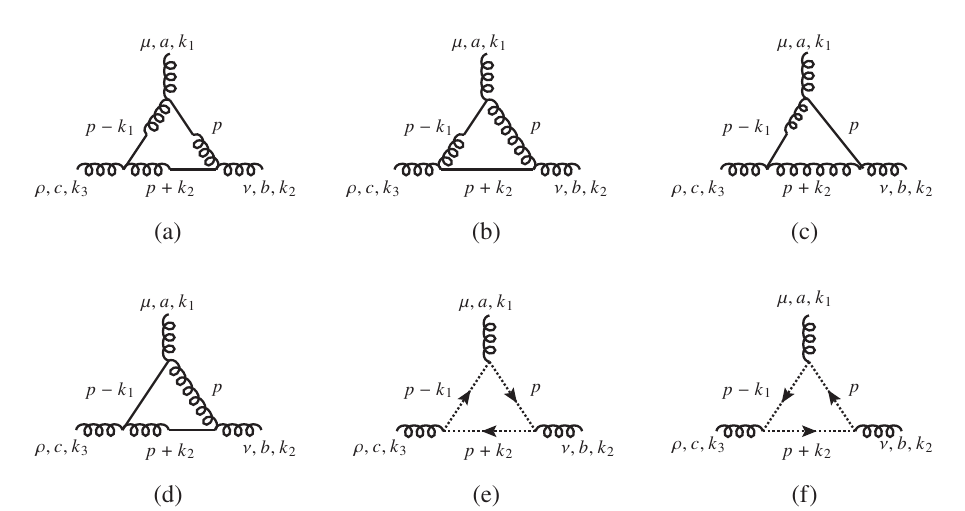}
    \caption{One-loop contributions [(a)--(f)] to the 1PI Green's function $AAA$. Permutations are omitted.} \label{fig:AAA}
\end{figure*}

Using the Feynman rules of Appendix~\ref{sec:FR}, the divergent parts of
the one-particle-irreducible (1PI) two- and three-point functions are
obtained from the diagrams of Figs.~\ref{fig:AAdiv}, \ref{fig:FAA1loop}
and~\ref{fig:AAA}. 
We write the results in terms of the constant
\begin{equation}\label{eq:ddef}
    d   = \frac{\mathcal{C} }{\epsilon} \equiv \frac{g^2 C_A}{16\pi^2\epsilon},
\end{equation}
where $C_A=N$ is the adjoint Casimir of $\mathrm{SU}(N)$. For the
${{F}}{{F}}$, ${{F}}A$ and $AA$ self-energies we find
\begin{subequations}\label{eq:twopointdiv}
    \begin{align}
        \Pi^{{{F}}{{F}}}_{\alpha\beta, \mu \nu } &= \frac14 d_{{{F}}{{F}}} \delta^{ab}(\eta_{\alpha\mu}\eta_{\beta\nu}-\eta_{\alpha\nu}\eta_{\beta\mu}), & d_{{{F}}{{F}}} &= \frac12(1+\xi) d, \label{eq:dFF}\\
        \Pi^{{{F}}A}_{\alpha\beta,\nu} &= \frac{i}{2} d_{{{F}}A} \delta^{ab}(\eta_{\alpha\nu}k_\beta-\eta_{\beta\nu}k_\alpha), & d_{{{F}}A} &= -\frac14(3-\xi) d, \label{eq:dFA}\\
        \Pi^{AA}_{\mu\nu} &= d_{AA} \delta^{ab}(k_\mu k_\nu-\eta_{\mu\nu}k^2), & d_{AA} &= \frac16(-1+3\xi) d. \label{eq:dAA}
    \end{align}
\end{subequations}
The transversality of $\Pi^{AA}_{\mu\nu}$, and of $\Pi^{{{F}}A}_{\alpha\beta,\nu}$
in the index $\nu$, is a direct consequence of the Slavnov--Taylor identities
[see Eq.~\eqref{eq:STof1} in Appendix~\ref{sec:STid}]. 

For the momentum-independent ${{F}}AA$ vertex of
Fig.~\ref{fig:FAA1loop}, the divergent part is proportional to the tree-level
structure,
\begin{equation}\label{eq:dFAA}
    \Gamma^{{{F}}AA}_{\rm div} = -d_{{{F}}AA} g f^{abc} I_{\mu \nu , \alpha \beta} , \qquad d_{{{F}}AA} = \frac{2 \xi -1}{4}  d, 
\end{equation}
where $ I_{\mu \nu , \alpha \beta} = ( \eta_{\mu \alpha} \eta_{\nu \beta} - \eta_{\mu \beta} \eta_{\nu \alpha} )/2$.

The ghost sector is the same as in the second-order formulation, which gives the well-known results~\cite{Frenkel:2017xvm}
\begin{equation}\label{eq:dghost}
    d_{\bar{c} c} = -(\widetilde Z_3 - 1) = \frac14(\xi -3)d \quad \text{and} \quad d_{\bar{c} A c} = -(\widetilde Z_{1} -1) =  \frac{\xi}{2} d,
\end{equation}
where $\widetilde Z_{3}$ and $\widetilde Z_{1}$ are the usual ghost renormalization constants of the second-order formulation in the $\overline{\mathrm{MS}}$ scheme.

The three- and four-point functions of the gauge field are also divergent.
The diagrams that contribute to the 1PI Green's function $AAA$ are shown in Fig.~\ref{fig:AAA}. At one-loop order, its divergent part is
\begin{equation}\label{eq:divAA}
    \Gamma_{\mathrm{div}}^{AAA} = -d_{AAA} i g f^{abc}
\left[
  \eta_{\mu\nu}(k_1-k_2)_\rho
+ \eta_{\nu\rho}(k_2-k_3)_\mu
+ \eta_{\rho\mu}(k_3-k_1)_\nu \right],
\end{equation}
where $d_{AAA} = d (6\xi + 1)/12$ in the first-order formulation. The calculation is given in Appendix~\ref{sec:OneLoop}. We do not compute the four-point function here, since its divergence is fixed by the Slavnov--Taylor identities [see Eq.~\eqref{eq:otherDiv}]. 

No other divergences appear. To see this, we consider the
superficial degree of divergence of a 1PI diagram with $E_A$ external
$A_\mu$ legs, $E_{{{F}}}$ external ${{F}}_{\mu\nu}$ legs and no external ghost legs,
\begin{equation}\label{eq:defDD}
    D=4-E_A-2E_{{{F}}}.
\end{equation}
The factor of $2$ multiplying $E_{{{F}}}$ reflects the
mass dimension $2$ of the auxiliary field. Thus, from the point of view of power counting, an external
auxiliary-field leg is equivalent to two external $A$ legs: replacing
one ${{F}}$ leg by two $A$ legs leaves $D$ unchanged.
Table~\ref{tab:SDD} lists $D$ for the Green's functions considered in this
section. For example, $\Gamma^{{{F}}AA}$ and $\Gamma^{AAAA}$ have the same degree, $D=0$. All functions with more external legs have $D<0$, so there are no other divergences. 

\begin{table}[t]
\centering
\caption{Superficial degree of divergence~\eqref{eq:defDD} of the 1PI Green's functions of the first-order formulation.}
\begin{tabular}{lcc}
\toprule
\midrule
Green's Function & $(E_A,E_{{{F}}})$ & $D$ \\
\midrule
$\Gamma^{AA}$          & $(2,0)$ & $2$ \\
$\Gamma^{AAA}$         & $(3,0)$ & $1$ \\
$\Gamma^{{{F}} A}$ & $(1,1)$ & $1$ \\
$\Gamma^{{{F}}{{F}}}$ & $(0,2)$ & $0$ \\
$\Gamma^{{{F}}AA}$ & $(2,1)$ & $0$ \\
$\Gamma^{AAAA}$        & $(4,0)$ & $0$ \\
$\Gamma^{{{F}} AAA}$        & $(3,1)$ & $-1$ \\
$\Gamma^{{{F}} {{F}} A}$        & $(1,2)$ & $-1$ \\
\bottomrule
\bottomrule
\end{tabular}
\label{tab:SDD}
\end{table}

\subsection{Counterterms at one-loop order}

We restrict the counterterms to the structures already present in the Lagrangian, and use them to cancel the divergent parts of the Green's functions of the gauge field $A_\mu^a$.
The most general renormalized Lagrangian of this form is
\begin{equation}\label{eq:lagrengen}
    \begin{split}
        {\mathcal{L}}^{(1)}_{R}  ={}&\frac{Z_{{{F}}{{F}}} }{4} {{F}}^{a   \mu \nu} {{F}}^{a}_{\mu \nu} - \frac{1}{2} {{F}}^{a   \mu \nu} [ Z_{{{F}}A} (\partial_{\mu} A^{a}_{\nu} - \partial_{\nu} A^{a}_{\mu} )+ Z_{{{F}}AA}  g f^{abc} A^{b}_{\mu} A^{c}_{\nu}] \\ & -\frac{Z_{\xi} }{2\xi}(\partial_\mu A^{a\mu})^2 + \partial^\mu\bar c^a [ \widetilde Z_{3} \partial_{\mu} \delta^{ab} + g \widetilde Z_{1} f^{apb} A^{p}_{\mu}]  c^b,
\end{split}
\end{equation}
where all fields and parameters are renormalized, and $ Z_{\alpha} = 1 + \delta Z_{\alpha} $, with $ \delta Z_{\alpha} $ the one-loop counterterm.

The factor $Z_{{{F}}{{F}}}$ can be absorbed in the other factors. 
Indeed, the rescaling ${{F}}^{a}_{\mu\nu}\to Z_{{{F}}{{F}}}^{-1/2}{{F}}^{a}_{\mu\nu}$ of the auxiliary field removes $Z_{{{F}}{{F}}}$ from the first term and changes $Z_{{{F}}A}\to Z_{{{F}}{{F}}}^{-1/2}Z_{{{F}}A}$ and $Z_{{{F}}AA}\to Z_{{{F}}{{F}}}^{-1/2}Z_{{{F}}AA}$. Since ${{F}}^{a}_{\mu\nu}$ is an auxiliary field, this rescaling does not change the Green's functions of the gauge field. Thus, we can set $Z_{{{F}}{{F}}}=1$ without loss of generality: the auxiliary field does not need to be renormalized. The renormalized Lagrangian is then
\begin{equation}\label{eq:lagren}
    \begin{split}
        {\mathcal{L}}^{(1)}_{R}  ={}&\frac{1}{4} {{F}}^{a   \mu \nu} {{F}}^{a}_{\mu \nu} - \frac{1}{2} {{F}}^{a   \mu \nu} [ Z_{{{F}}A} (\partial_{\mu} A^{a}_{\nu} - \partial_{\nu} A^{a}_{\mu} )+ Z_{{{F}}AA}  g f^{abc} A^{b}_{\mu} A^{c}_{\nu}] \\ & -\frac{Z_{\xi} }{2\xi}(\partial_\mu A^{a\mu})^2 + \partial^\mu\bar c^a [ \widetilde Z_{3} \partial_{\mu} \delta^{ab} + g \widetilde Z_{1} f^{apb} A^{p}_{\mu}]  c^b.
\end{split}
\end{equation}

This Lagrangian is obtained from the bare one by a multiplicative rescaling of the gauge and ghost fields only,
\begin{equation}\label{eq:ZFdef}
    A^{Ba}_{\mu} = Z_{A}^{1/2} A_{\mu}^{a}, \quad c^{Ba} = \widetilde Z_{3}^{1/2 }  c^{a}, \quad \bar c^{Ba} = \widetilde Z_{3}^{1/2 }  \bar c^{a} \quad \text{and} \quad {{F}}_{\mu\nu}^{Ba} = {{F}}_{\mu\nu}^{a},
\end{equation}
together with a renormalization of the coupling, $ g^{B} = Z_{g} g $, and of the gauge parameter, $ \xi^{B} = Z_{A}\xi$, so that $Z_{\xi}=1$. The counterterm factors in Eq.~\eqref{eq:lagren} are then 
\begin{equation}\label{eq:relationsZZ}
        Z_{{{F}}A} = Z_{A}^{1/2} \quad \text{and} \quad
        Z_{{{F}}AA} = Z_{g} Z_{A}.
\end{equation}
The ghost vertex counterterm is not independent: the Slavnov--Taylor
identities give $\widetilde{Z}_{1} = Z_{g}\widetilde{Z}_{3}Z_{A}^{1/2}$, so it is fixed
by $Z_{g}$, $\widetilde{Z}_{3}$ and $Z_{A}$ (see Appendix~\ref{sec:STid}).

We now require that the counterterms cancel all the divergences of the Green's functions of the field $A_\mu^a$ at one-loop order. After the auxiliary field is eliminated, the $AA$, $AAA$ and $AAAA$ terms of the effective Lagrangian are multiplied by $Z_{{{F}}A}^{2}$, $Z_{{{F}}A}Z_{{{F}}AA}$ and $Z_{{{F}}AA}^{2}$, respectively, which gives the conditions
\begin{subequations}\label{eq:renZ}
    \begin{align}\label{eq:renZFA}
        2(Z_{{{F}}A} -1)  ={}& - \left(d_{AA} - d_{{{F}}{{F}}} + 2 d_{{{F}}A} \right) = Z_{3} -1, \\ \label{eq:Zcon2}
        Z_{{{F}}AA} + Z_{{{F}}A} -2  ={}& - (d_{AAA} + d_{{{F}}AA} +d_{{{F}}A} - d_{{{F}}{{F}}})    = Z_{1} -1, \\
        2(Z_{{{F}}AA} - 1) ={}& Z_{4} -1, \\
        \widetilde Z_{3} -1 ={}& -d_{\bar{c} c}, \\
        \widetilde Z_{1} -1 ={}& -d_{\bar{c} A c},
    \end{align}
\end{subequations}
where $Z_{3}$, $Z_{1}$ and $Z_{4}$ are the standard second-order
renormalization constants of the $AA$, $AAA$ and $AAAA$ Green's
functions, and $\widetilde Z_{3}$ and $\widetilde Z_{1}$ are the usual second-order renormalization constants of the ghost self-energy and of the $\bar{c} A_{\mu} c$ vertex~\cite{Frenkel:2017xvm}. Note that the self-energies of the auxiliary field, $d_{{{F}}A}$ and $d_{{{F}}{{F}}}$, enter these conditions only through the effective $AA$ and $AAA$ functions.

The standard values of these constants at one-loop order in the $\overline{\mathrm{MS}}$ scheme are~\cite{muta1987}
\begin{subequations}\label{eq:thefactorsZ}
    \begin{align}\label{eq:Z1Z2Z4}
        Z_{1} ={}& 1- d \left( \frac{3 \xi}{4} - \frac{17}{12} \right),\\
        Z_{3} ={}& 1- \frac{d}{2}  \left( \xi - \frac{13}{3}  \right),\\
        Z_{4} ={}&1- d \left( \xi - \frac{2}{3}  \right), \\
        \widetilde Z_{1} ={}& 1 -d \frac{\xi}{2} , \\
        \widetilde Z_{3} ={}& 1 - \frac{1}{4} d (\xi - 3).
    \end{align}
\end{subequations}
The first two conditions in Eq.~\eqref{eq:renZ} fix the two factors, 
\begin{equation}\label{eq:solZ}
    Z_{{{F}} A} = Z_{3}^{1/2}, \qquad Z_{{{F}} AA} = Z_{1}Z_{3}^{-1/2},
\end{equation}
and the third one is then satisfied, since $Z_{4}+Z_{3}=2Z_{1}$ at one-loop order. 

Substituting this result in Eq.~\eqref{eq:relationsZZ}, we obtain the renormalization factors of Eq.~\eqref{eq:ZFdef},
\begin{equation}\label{eq:renZfactors}
    Z_{A} = Z_{3}, \qquad
    Z_{g}  = 1 - \frac{11}{6}d, \qquad
    \widetilde Z_{3} = 1 - \frac{1}{4} d (\xi - 3).
\end{equation}
Thus $Z_{g}$ is manifestly gauge independent and reproduces the one-loop
coefficient of the $\beta$ function, $\beta_{0} = \frac{11}{3} C_{A}$, responsible for
asymptotic freedom~\cite{Gross:1973id,Politzer:1973fx}.

\subsubsection{Slavnov--Taylor identities}
The remaining divergences are not independent. The divergent part of the four-point
function $AAAA$, for instance, is fixed by the Slavnov--Taylor identities,
\begin{equation}\label{eq:otherDiv}
    Z_{4} = Z_{g}^{2} Z_{A}^{2} .
\end{equation}
More generally, the Slavnov--Taylor identities imply the relation (the master equation is shown in Appendix~\ref{sec:STid})
\begin{equation}\label{eq:STwithZ-main}
    \frac{\widetilde{Z}_{1}}{\widetilde{Z}_{3}}
    = \frac{Z_{1}}{Z_{3}}
    = \frac{Z_{4}}{Z_{1}}
    = \frac{Z_{{{F}}AA}}{Z_{{{F}}A}}  ,
\end{equation}
where $Z_{1}$ and $Z_{3}$ are the usual renormalization constants of the second-order Yang--Mills theory
and $\widetilde{Z}_{1}$, $\widetilde{Z}_{3}$ those of its ghost sector. The first
equality holds because the ghost sector of the first-order theory is the same as that of the
second-order theory. Using Eq.~\eqref{eq:STwithZ-main}, all renormalization constants can be
obtained from $Z_{{{F}}A}$ (equivalently $Z_{A}$), $\widetilde{Z}_{3}$ and $\widetilde{Z}_{1}$
alone, in analogy with the second-order case, where $Z_{3}$ is combined with
the ghost renormalization constants. The constants in Eq.~\eqref{eq:solZ}
satisfy Eq.~\eqref{eq:STwithZ-main}, which shows that our renormalization procedure is consistent with the BRST symmetry at one-loop order.

\subsection{Renormalization to all orders}
These results are not restricted to one loop. Since the rescaling of the auxiliary field is exact, $Z_{FF}=1$ can be chosen at any order. With the relations~\eqref{eq:relationsZZ} and $\widetilde Z_{1}=Z_{g}\widetilde Z_{3}Z_{A}^{1/2}$, the renormalized Lagrangian~\eqref{eq:lagren} is the bare first-order Lagrangian written in terms of the renormalized quantities,
\begin{equation}\label{eq:lagbare}
\mathcal{L}^{(1)}_{R}=\frac{1}{4}F^{a\mu\nu}F^{a}_{\mu\nu}-\frac{1}{2}F^{a\mu\nu}\left(\partial_{\mu}A^{Ba}_{\nu}-\partial_{\nu}A^{Ba}_{\mu}+g^{B}f^{abc}A^{Bb}_{\mu}A^{Bc}_{\nu}\right)-\frac{1}{2\xi^{B}}(\partial_{\mu}A^{Ba\mu})^{2}+\partial^{\mu}\bar c^{Ba}D^{ab}_{\mu}(A^{B})c^{Bb},
\end{equation}
with the bare quantities of Eq.~\eqref{eq:ZFdef} and $F^{Ba}_{\mu\nu}=F^{a}_{\mu\nu}$. It is therefore invariant under the BRST transformations~\eqref{eq:BRSTvar} written in terms of bare quantities, and the Slavnov--Taylor identities hold to all orders.

The quadratic term of the auxiliary field does not depend on the other fields, so the Gaussian integration over $F^{a}_{\mu\nu}$ is exact and gives only a field-independent constant. Thus, we obtain the renormalized second-order Lagrangian
\begin{equation}\label{eq:renormalizedSE}
\begin{split}
\mathcal{L}^{(2)}_{R}={}& -\frac{Z_{FA}^{2}}{4}\left(\partial_{\mu}A^{a}_{\nu}-\partial_{\nu}A^{a}_{\mu}\right)^{2}
-\frac{Z_{FA}Z_{FAA}}{2}\,g f^{abc}\left(\partial_{\mu}A^{a}_{\nu}-\partial_{\nu}A^{a}_{\mu}\right)A^{b\mu}A^{c\nu}
-\frac{Z_{FAA}^{2}}{4}\,g^{2}f^{abe}f^{cde}A^{a}_{\mu}A^{b}_{\nu}A^{c\mu}A^{d\nu}\\
& -\frac{Z_{\xi}}{2\xi}(\partial_\mu A^{a\mu})^2 + \partial^\mu\bar c^a \left[ \widetilde Z_{3} \partial_{\mu} \delta^{ab} + g \widetilde Z_{1} f^{apb} A^{p}_{\mu}\right]  c^b .
\end{split}
\end{equation}
In the standard renormalized second-order Lagrangian, the three terms of $-\frac{1}{4}f^{a}_{\mu\nu}f^{a\mu\nu}$ are multiplied by $Z_{3}$, $Z_{1}$ and $Z_{4}$, respectively. Comparing term by term, we find
\begin{equation}\label{eq:equationallorder}
    Z_{3}=Z_{FA}^{2}, \qquad Z_{1}=Z_{FA}Z_{FAA} \qquad \text{and} \qquad Z_{4}=Z_{FAA}^{2},
\end{equation}
while the gauge-fixing and ghost terms are the same in both formulations. The three conditions~\eqref{eq:equationallorder} determine only two factors, but they are consistent to all orders, since $Z_{4}=Z_{1}^{2}/Z_{3}$ is the Slavnov--Taylor identity~\eqref{eq:STwithZ-main}. The one-loop calculation above is an explicit check of this result.

Since the second-order theory is multiplicatively renormalizable to all orders~\cite{Zinn-Justin:1974ggz, Piguet:1995er}, the generating functional with sources for $A^{a}_{\mu}$ and the ghosts is the same in both formulations, and all connected Green's functions of these fields are finite. This does not apply to the one-particle-irreducible functions with external auxiliary-field legs, which are not separately finite (see Sec.~\ref{sec:comparison}). Also, the shift $\Delta\mathcal{L}$ of the screened expansion depends only on $A^{a}_{\mu}$ and is finite, so the same argument applies in Sec.~\ref{sec:screened}.

\subsection{Comparison with the field-redefinition approach}\label{sec:comparison}
It is worth making explicit how the present scheme differs
from that of Ref.~\cite{Frenkel:2017xvm}. After the auxiliary field is integrated out, ${{F}}_{\mu\nu}^{a}$ corresponds to the composite operator $f_{\mu\nu}^{a}(A)=\partial_\mu A_\nu^{a}-\partial_\nu A_\mu^{a}+g(A_\mu\wedge A_\nu)^{a}$, with $(A_\mu\wedge A_\nu)^{a}=f^{abc}A_\mu^{b}A_\nu^{c}$. Its two-point function is, for instance,
\begin{equation}
    \begin{split}
        \langle 0|T f_{\mu \nu}^{a} (A) f_{\alpha \beta}^{b} (A) | 0 \rangle ={}&\langle 0|T ( \partial_{\mu} A_{\nu}^{a} - \partial_{\nu} A_{\mu}^{a} ) ( \partial_{\alpha} A_{\beta}^{b} - \partial_{\beta} A_{\alpha}^{b} ) | 0 \rangle
 \\ &+ g \langle 0|T (A_{\mu} \wedge A_{\nu})^{a}   ( \partial_{\alpha} A_{\beta}^{b} - \partial_{\beta} A_{\alpha}^{b} )| 0 \rangle+ g \langle 0|T    ( \partial_{\mu} A_{\nu}^{a} - \partial_{\nu} A_{\mu}^{a} )(A_{\alpha} \wedge A_{\beta})^{b}| 0 \rangle
 \\ &+ g^{2} \langle 0|T (A_{\mu} \wedge A_{\nu})^{a} (A_{\alpha} \wedge A_{\beta})^{b} | 0 \rangle ,
    \end{split}
\end{equation}
which contains a term with two elementary fields, two mixed terms and a term with two composite operators. In
Ref.~\cite{Frenkel:2017xvm}, this composite structure is renormalized
directly: the bare field ${{F}}^{B}_{\mu\nu}$ is defined through a
non-linear field redefinition, which takes into account how the
linear ($\partial A$) and quadratic ($g A^{2}$) parts of $f(A)$
mix under renormalization, with $Z_{{{F}}A}$ and $Z_{{{F}}AA}$
as the entries of this mixing.

In the scheme adopted here, $Z_{{{F}}A}$ and $Z_{{{F}}AA}$ are instead ordinary
multiplicative counterterms of the structures already present in
$\mathcal L^{(1)}$, Eq.~\eqref{eq:lagren}, and the mixing of the composite operator $f(A)$ is not considered.
Thus, Ref.~\cite{Frenkel:2017xvm} renormalizes both the field $A_\mu^a$
and the composite operator $(A_\mu\wedge A_\nu)^a$.
Here we show that it is sufficient to renormalize the gauge field, the ghosts and the coupling, exactly as in the second-order theory, while the auxiliary field is not renormalized, $Z_{{FF}}=1$. This makes all the Green's functions of the gauge field finite. The Green's functions with external ${{F}}$ legs remain divergent, and their renormalization requires the non-linear field redefinition of Ref.~\cite{Frenkel:2017xvm}.

\section{Screened massive expansion} \label{sec:sme-soym}
Before turning to the first-order formulation, we briefly review the screened massive expansion in the standard second-order Yang--Mills theory. The SME is an analytical approach to the nonperturbative regime of Yang--Mills theory that uses only perturbative tools~\cite{Siringo:2015wtx}. It follows the idea of optimized perturbation theory \cite{yukalov1976,*yukalov2019,Gandhi:1990yj,Gandhi:1992xd,Krein:1997gt,Stevenson:1981vj,Kneur:2010ss,Krein:2013iaj,Kneur:2021dfo,Camara:2025zmb}, a method widely used to improve the convergence of perturbative expansions in quantum field theory: a new term is added to the Lagrangian and subtracted again, so that the total action is unchanged while the expansion is reorganized around a different free propagator. 
In the SME this term is a transverse mass term, and the approach has been successful in describing the dynamical generation of a gluon mass in the infrared regime of quantum chromodynamics (QCD)~\cite{Siringo:2015wtx,Siringo:2018uho}. 

At a finite order of the expansion, the gauge independence of physical quantities holds only approximately, and it becomes a selection principle: in linear covariant gauges, imposing it on the poles fixes the one-loop gluon propagator up to the overall energy scale~\cite{Siringo:2018uho}. In this work we follow a simpler route and fix the parameters by fitting the lattice data in the Landau gauge, as in Ref.~\cite{Siringo:2015wtx}. Both procedures give consistent results, as we will discuss in Sec.~\ref{sec:RP}.
The SME has since been extended to finite temperature~\cite{Siringo:2021fxo,Comitini:2025cnu} and density~\cite{Comitini:2024xjh} and to the quark propagator~\cite{Comitini:2021kxj}, combined with the Dyson--Schwinger equations~\cite{Siringo:2022hmf}, used to study the complex-conjugate poles of the gluon propagator~\cite{Siringo:2022dzm}, and improved with the renormalization group~\cite{Comitini:2020ozt}.

Let us consider the $\mathrm{SU}(N)$ Yang--Mills theory in a linear covariant gauge. The
renormalized Lagrangian reads
\begin{equation}\label{eq:lag2}
    \mathcal{L} = \mathcal{L}^{(2)}_{\text{YM}} + \mathcal{L}_{\text{gf}}
                + \mathcal{L}_{\text{gh}} + \mathcal{L}_{\text{CT}},
\end{equation}
where
\begin{subequations}\label{eq:lagdef}
    \begin{align}\label{eq:lagym2}
        \mathcal{L}_{\text{YM}}^{(2)} ={}& - \frac{1}{4} {{f}}^{a\mu \nu} {{f}}_{\mu \nu}^{a}, \\
        \mathcal{L}_{\text{gf}} ={}& - \frac{1}{2 \xi} ( \partial_{\mu} A^{a \mu} )^{2}, \\
        \mathcal{L}_{\text{gh}} ={}& \partial^{\mu} \bar{c}^{a} D_{\mu}^{ab} (A) c^{b} ,
    \end{align}
\end{subequations}
and $\mathcal{L}_{\text{CT}}$ is the usual counterterm Lagrangian. 
Here
${{f}}^a_{\mu\nu}=\partial_\mu A^a_\nu-\partial_\nu A^a_\mu+gf^{abc}A^b_\mu A^c_\nu$
is the Yang--Mills field-strength tensor.

In the SME, the expansion point of the perturbative series is
shifted in such a way that the transverse gluons have a mass already at
tree level. The kinetic and interaction parts
of the Lagrangian are changed to
\begin{equation}\label{eq:newlag0}
    \mathcal{L}'_{0} = \mathcal{L}_{0} + \Delta \mathcal{L}
    \quad \text{and} \quad
    \mathcal{L}_{\text{int}}' = \mathcal{L}_{\text{int}} - \Delta \mathcal{L},
\end{equation}
so that the total Lagrangian is unchanged, while the perturbative expansion is reorganized
around a massive gluon propagator. Omitting the color indices,
the shift $\Delta\mathcal{L}$ is defined in momentum space
as~\cite{Siringo:2015wtx}
\begin{equation}\label{eq:shiftlag}
    \Delta \mathcal{L} = \frac{1}{2} A_{\mu}^{a} (p)
    {\left[ i \Delta_{m}^{-1}{}^{\mu \nu}
          - i \Delta_{0}^{-1}{}^{\mu \nu} \right]} A_{\nu}^{a} (-p)
    \equiv \frac{m^{2}}{2} A_{\mu}^{a} t^{\mu \nu}(p) A_{\nu}^{a},
\end{equation}
where $\Delta_{0}$ is the usual gluon propagator,
\begin{equation}\label{eq:propg}
    \Delta_{0}{}_{ab}^{\mu \nu}(p)
    = - \frac{i \delta^{ab}}{p^{2}}
      {\left( t^{\mu \nu}(p) + \xi \ell^{\mu \nu}(p) \right)} ,
\end{equation}
with $t^{\mu \nu}(p) = \eta^{\mu \nu} - p^{\mu} p^{\nu}/p^{2}$ and
$\ell^{\mu\nu}(p) = p^{\mu} p^{\nu}/p^{2}$, and $\Delta_{m}$ is the screened
tree-level propagator,
\begin{equation}\label{eq:propgm}
    \Delta_{m}{}_{ab}^{\mu \nu}(p)
    = - i \delta^{ab}
      {\left( \frac{t^{\mu \nu}(p)}{p^{2} - m^{2}}
            + \xi \frac{\ell^{\mu \nu}(p)}{p^{2}} \right)} .
\end{equation}

The full gluon propagator is obtained by dressing the tree-level one with the proper
polarization, which is transverse, $\Pi^{\mu\nu} = \Pi(p) t^{\mu\nu}$. At lowest order the insertion of
$-\Delta\mathcal{L}$ cancels the mass in Eq.~\eqref{eq:propgm} and restores the massless tree-level propagator. Since our results will be compared with the lattice data, we write the dressed propagator directly in Euclidean space, where its transverse part is
\begin{equation}\label{eq:dressed}
    \Delta^{-1}(p) = p^{2}  - \Pi(p).
\end{equation}
Here $p^{2}$ is the Euclidean momentum squared and $\Pi(p)$ denotes the loop contributions. In the same way, the gluon and ghost dressing functions are
\begin{equation}\label{eq:dressfun}
    \zeta  (p) = p^{2} \Delta(p), \qquad J(p) = -p^{2} \mathcal{G}(p),
\end{equation}
where $\mathcal{G}$ is the full ghost propagator.

The subtracted term $-\Delta\mathcal{L}$ is treated as a two-point interaction vertex of
order $\mathcal{O}(g^{0})$, which is inserted to all orders together with the ordinary
vertices. This is why the expansion is organized by the number of vertices rather than
by powers of $g$, as discussed in Sec.~\ref{sec:double}. Summing the insertions on a
single line gives back the massless propagator~\eqref{eq:propg}, so that no
approximation is involved: the parameter $m$ is not a physical mass and cancels
if the expansion is carried out to all orders. Furthermore,
$\Delta\mathcal{L}$ is finite, and no mass counterterm is required: the
divergent mass terms generated by the expansion cancel among themselves. The
renormalization constants of Eq.~\eqref{eq:lag2} and the ultraviolet behavior of the
theory are therefore not affected. Note that only the transverse gluon modes acquire a
mass, while the longitudinal modes and the ghosts remain massless.

The purpose of this reorganization is not the tree-level mass itself, which is canceled by the insertion of $-\Delta\mathcal{L}$, but the infrared behavior of the dressed propagator. Gauge invariance forbids any shift of the pole at finite order in the standard expansion, so a dynamical gluon mass cannot be generated perturbatively~\cite{Cornwall:1981zr}. In the screened expansion the tree-level mass is canceled exactly, while the loop corrections leave a finite mass term, so that $\Delta^{-1}(0)$ is nonzero and of order $\alpha m^{2}$. The dressed propagator is therefore finite in the infrared, in agreement with the lattice data~\cite{Bogolubsky:2009dc}, while the ultraviolet behavior is unchanged.

\section{Screened massive expansion in first-order form}\label{sec:screened}
In this section, we consider the SME in the first-order formulation of Yang--Mills theory.
The renormalized Lagrangian of the first-order theory, Eq.~\eqref{eq:lagren}, can be written as
\begin{equation}\label{eq:lagYM1tot}
    \mathcal{L}^{(1)}_{\text{tot}} = \mathcal{L}^{(1)}_{\text{YM}} + \mathcal{L}_{\text{gf}}
        + \mathcal{L}_{\text{gh}} + \mathcal{L}^{(1)}_{\text{CT}},
\end{equation}
where $\mathcal{L}^{(1)}_{\text{YM}}$ is the gauge-invariant part, given by the first two terms of Eq.~\eqref{eq:lagYM1-main}. The Lagrangians $\mathcal{L}_{\text{gf}}$ and $\mathcal{L}_{\text{gh}}$ are given in Eq.~\eqref{eq:lagdef}, and the counterterm Lagrangian $\mathcal{L}^{(1)}_{\text{CT}}$ follow from Eq.~\eqref{eq:lagrengen}.
The ghost sector is the same as in the second-order theory, as already used in Sec.~\ref{sec:renorm}.

Adding the term~\eqref{eq:shiftlag} to the kinetic part of
Eq.~\eqref{eq:lagYM1tot}, we find the tree-level propagators
\begin{subequations}\label{eq:FRpropYM1}
    \begin{align}
        \langle A^{a}_{\mu} (-p) A^{b}_{\nu} (p) \rangle
            &= (\Delta_{m}){}_{\mu \nu}^{ab} (p),
            \label{eq:propAAYM1}
            \\
        \langle A^{a}_{\mu} (-p) {{F}}^{b}_{\lambda \sigma} (p) \rangle
            &= - \frac{p_{\lambda} \eta_{\sigma \mu} - p_{\sigma} \eta_{\lambda \mu}}
                      {p^{2} - m^{2}} \delta^{ab} ,
            \label{eq:propAFYM1}
            \\
        \langle {{F}}^{a}_{\alpha \beta} (-p) A^{b}_{\nu} (p) \rangle
            &= \frac{p_{\alpha} \eta_{\beta \nu} - p_{\beta} \eta_{\alpha \nu}}
                    {p^{2} - m^{2}} \delta^{ab} ,
            \label{eq:propFAYM1}
            \\
        \langle {{F}}^{a}_{\alpha \beta} (-p) {{F}}^{b}_{\lambda \sigma} (p) \rangle
            &= 2 i \left[ I_{\alpha \beta \lambda \sigma}
               + \frac{L_{\alpha \beta \lambda \sigma}(p)}{p^{2} - m^{2}} \right] \delta^{ab},
            \label{eq:propFFYM1}
    \end{align}
\end{subequations}
where $I_{\alpha\beta\lambda\sigma} = ( \eta_{\alpha \lambda} \eta_{\beta \sigma} - \eta_{\alpha \sigma} \eta_{\beta \lambda} )/2$ and
$L_{\alpha\beta\lambda\sigma}(p) = -( p_{\alpha} p_{\lambda} \eta_{\beta \sigma} - p_{\alpha} p_{\sigma} \eta_{\beta \lambda} - p_{\beta} p_{\lambda} \eta_{\alpha \sigma} + p_{\beta} p_{\sigma} \eta_{\alpha \lambda })/2$.
The propagator of the gauge field
$A^{a}_{\mu}$ is the same in both formulations.
The propagators with the auxiliary field are new: both $\langle {{F}}{{F}} \rangle$ and $\langle {{F}}A \rangle$
have a pole at $p^{2} = m^{2}$, which comes from the screening of the transverse gluon
modes.

\subsection{Double expansion in the Landau gauge and mass divergences}\label{sec:double}

We work in the Landau gauge and adopt the double expansion of
Ref.~\cite{Siringo:2015wtx}, to which we refer for the general argument. The shift
$\Delta\mathcal{L}$ of Eq.~\eqref{eq:shiftlag} is included in the kinetic part of
Eq.~\eqref{eq:lagYM1tot} and removed again from the interaction, where it becomes a
two-point vertex of order $\mathcal{O}(g^0)$. 
The graphs are then classified by the
number $n$ of vertices and by the number $\ell$ of loops, and we
keep $n\le 3$ and $\ell\le 1$ (the \emph{minimal approximation}). Since
$\Delta\mathcal{L}$ is transverse, no longitudinal term is generated at
any order, and in the Landau gauge the longitudinal sector decouples exactly as
in the second-order theory.

Two features are specific to the first-order formulation. First, the interaction
contains only cubic vertices, the momentum-independent $FAA$ vertex and the
ghost-gluon vertex, and no four-gluon vertex, so the tadpole graphs of
the second-order expansion are absent. Second, the screening is not
restricted to the gauge-field line: through the inverse of the bilinear
operator, the pole at $p^2=m^2$ also appears in $\langle FA\rangle$ and
$\langle FF\rangle$, see Eq.~\eqref{eq:FRpropYM1}, and the insertions of the two-point vertex on
these lines must be counted as well. It is therefore not obvious that
the divergent mass terms still cancel at the same order, and this has to be
checked explicitly.

\begin{figure*}[t]
    \includegraphics[width=0.8\textwidth]{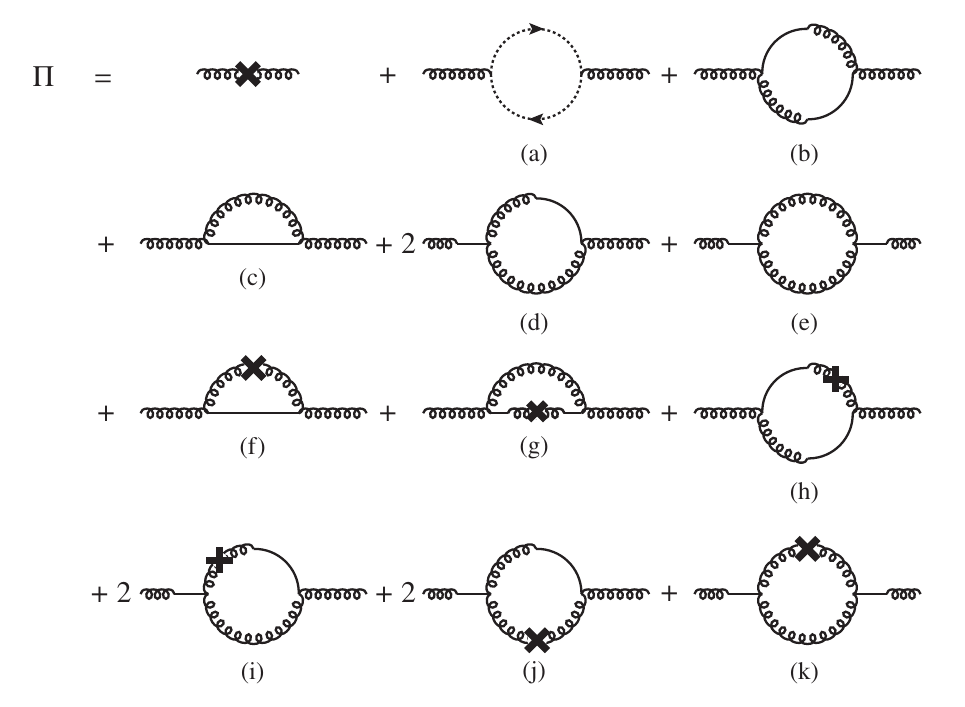}
    \caption{Effective gauge-field self-energy $ \Pi $ in the screened massive expansion up to $n=3$ at one-loop order. The cross denotes an insertion of the two-point vertex $-im^2 t_{\mu\nu} \delta^{ab} $. Graphs (f)--(k) follow from (a)--(e) through Eq.~\eqref{eq:derivativetrick}.}
    \label{fig:doubleexp}
\end{figure*}

Inserting the two-point vertex once in an internal line of a one-loop graph
produces a divergence that is exactly minus the mass divergence of the original
graph, while the part proportional to $p^2$ is not changed. A second insertion
gives a finite contribution.\footnote{See Appendix~\ref{sec:OLMD} for more details.} At one loop it is then sufficient to keep a single
insertion per graph, that is, $n=3$, which is the same truncation required in
the second-order case. This is expected, since $F^a_{\mu\nu}$
enters the action quadratically, and integrating it out maps the first-order
graphs onto the second-order ones without changing the number of mass insertions. We
have verified explicitly that no divergent mass term survives in the effective
self-energy of Eq.~\eqref{eq:appeff}. Moreover, the graphs with external auxiliary-field legs do not produce such a
term in the first place: as shown in Table~\ref{tab:poldiv}, the divergences of
the graphs of Figs.~\ref{fig:doubleexp}(d) and~\ref{fig:doubleexp}(e) are proportional to $p^2$ alone.

The graphs that contribute to the effective gauge-field self-energy (see Appendix~\ref{sec:effgauge}) are
shown in Fig.~\ref{fig:doubleexp}. For $n=1$, $\ell=0$, the insertion of
$-\Delta\mathcal{L}$ removes the tree-level mass, so that the massless propagator is recovered at this order. The
one-loop graphs built from the $FAA$ and ghost-gluon vertices appear at $n=2$,
and each of them is accompanied at $n=3$ by the graphs with one insertion on an
internal line.

\begin{figure*}[t]
    \includegraphics[width=0.687\textwidth]{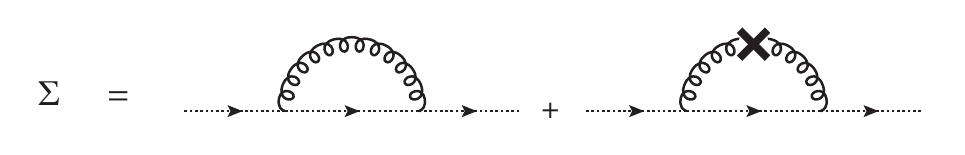}
    \caption{Ghost self-energy $\Sigma$ in the screened massive expansion up to $n=3$ at one-loop order.}
    \label{fig:ghostdoubleexp}
\end{figure*}

The ghost sector, shown in Fig.~\ref{fig:ghostdoubleexp}, is the same as in the
second-order theory, because the auxiliary field does not couple to the ghosts.
It contains the usual one-loop graph at $n=2$ and, at $n=3$, the graph with one
insertion on the internal gauge-field line. The ghost propagator itself remains
massless.

A single insertion on a screened line amounts to~\cite{Siringo:2015wtx}
\begin{equation} \label{eq:derivativetrick}
    \Delta_{m}^{\mu\rho}(p)\left[-im^{2}t_{\rho\sigma}(p)  \right]\Delta_{m}^{\sigma\nu}(p)
= -m^{2}\frac{\partial}{\partial m^{2}}\Delta_{m}^{\mu\nu}(p),
\end{equation}
so the $n=3$ graphs follow from the $n=2$ ones by acting with
$-m^2\partial/\partial m^2$, as already noticed in Ref.~\cite{Siringo:2015wtx}. For
the ghost self-energy we then have
\begin{equation}
\Sigma=\left(1-m^{2}\frac{\partial}{\partial m^{2}}\right)\Sigma_{0}(s),\qquad s=\frac{p^{2}}{m^{2}},
\label{eq:sigmatot}
\end{equation}
where $\Sigma_0$ is the one-loop graph evaluated with the screened gauge-field
propagator. 
For a term of the form $p^{2}h(s)$ this gives $(1+s\partial/\partial s)p^{2}h(s)$, while the derivative of $\log(\mu^{2}/m^{2})$ gives an additional finite term (see Appendix~\ref{sec:OLMD}). The same operation applies to the polarization of
Fig.~\ref{fig:doubleexp}, now with the insertions on the $\langle FA\rangle$ and $\langle FF\rangle$ lines included. 

The derivative trick~\eqref{eq:derivativetrick} holds in the first-order formulation, since the propagators satisfy the following relations
\begin{subequations}
\begin{align}
-m^{2}\frac{\partial}{\partial m^{2}}\langle F^{a}_{\mu\nu}(-p)A^{b}_{\sigma}(p)\rangle
&= \langle F^{a}_{\mu\nu}(-p)A^{c}_{\rho}(p)\rangle\left[-im^{2}t^{\rho\alpha}(p)\delta^{cd}\right]\langle A^{d}_{\alpha}(-p)A^{b}_{\sigma}(p)\rangle, \\
-m^{2}\frac{\partial}{\partial m^{2}}\langle F^{a}_{\mu\nu}(-p)F^{b}_{\pi\tau}(p)\rangle
&= \langle F^{a}_{\mu\nu}(-p)A^{c}_{\rho}(p)\rangle\left[-im^{2}t^{\rho\alpha}(p)\delta^{cd}\right]\langle A^{d}_{\alpha}(-p)F^{b}_{\pi\tau}(p)\rangle
\end{align}
\end{subequations}
that can be easily verified using Eq.~\eqref{eq:FR1orderYM1}.

\subsection{Constant diagrams} \label{sec:Cdiag}
We begin with the constant diagrams, i.e., those evaluated at zero external
momentum. 
From now on all results are given in Euclidean space, obtained by the Wick rotation $p^{2}\to-p^{2}$, so that $p^{2}$ denotes the Euclidean momentum squared.
The ghost self-energy
vanishes in this limit: the ghost-gluon vertex is proportional to the
external momentum, so $\Sigma(k)$ is proportional to $k^{2}$, and the screening does not
change this. Therefore, only the diagrams of Fig.~\ref{fig:doubleexp} contribute.

The diagram of Fig.~\ref{fig:doubleexp}(a) gives
\begin{equation}\label{eq:diag4a}
    \Pi_{4a} (0) = 0,
\end{equation}
since the ghost is massless. For the diagram of Fig.~\ref{fig:doubleexp}(b) we find, in $4 - 2 \epsilon$ dimensions and in the $\overline{\mathrm{MS}}$ scheme,
\begin{equation}\label{eq:diag4b}
    \Pi_{4b} (0) = -   \frac{ 3m^{2}\mathcal{C}}{2}
    \left( \frac{1}{3} + \frac{1}{\epsilon} + \log\frac{\mu^{2}}{m^{2}} \right), 
\end{equation}
where $ \mathcal{C} = C_{A} g^{2} / (16 \pi^{2} )$ and $ C_{A} = N$ is the adjoint Casimir of $\mathrm{SU}(N)$.
The corresponding crossed diagram, Fig.~\ref{fig:doubleexp}(h), is obtained with Eq.~\eqref{eq:derivativetrick},
\begin{equation}\label{eq:diag4h}
    \Pi_{4h} (0) =- m^{2} \frac{\partial \Pi_{4b} (0)}{\partial m^{2}} = \frac{3  m^{2}\mathcal{C}}{2}
\left( \frac{1}{\epsilon} + \log\frac{\mu^{2}}{m^{2}} - \frac{2}{3} \right). 
\end{equation}
The mass divergence in Eq.~\eqref{eq:diag4b} cancels against that
of Eq.~\eqref{eq:diag4h}, as expected.

The diagram of Fig.~\ref{fig:doubleexp}(c) gives
\begin{equation}\label{eq:diag4c}
    \Pi_{4c} (0) =  \frac{3 m^{2}\mathcal{C}}{4}
\left( \frac{1}{\epsilon} + \log\frac{\mu^{2}}{m^{2}} - \frac{1}{6} \right),
\end{equation}
and the corresponding crossed diagrams, Figs.~\ref{fig:doubleexp}(f) and~\ref{fig:doubleexp}(g), give
\begin{equation}\label{eq:diag4fg}
    \Pi_{4f+4g} (0) = - m^{2} \frac{\partial \Pi_{4c} (0)}{\partial m^{2}} =- \frac{3  m^{2}\mathcal{C}}{4}
\left( \frac{1}{\epsilon} + \log\frac{\mu^{2}}{m^{2}} - \frac{7}{6} \right).
\end{equation}

The graphs with external auxiliary-field legs do not contribute to $\Delta^{-1}(0)$. To see this, consider the matrix of 1PI two-point functions of $A^a_\mu$ and $F^a_{\alpha\beta}$. The inverse gluon propagator is its Schur complement,
\begin{equation}\label{eq:schur}
\Delta^{-1}=\Gamma_{AA}-\Gamma_{AF}\,\Gamma_{FF}^{-1}\,\Gamma_{FA}.
\end{equation}
The mixing $\Gamma_{FA}$ carries three Lorentz indices and is antisymmetric in the pair carried by $F^a_{\alpha\beta}$. Lorentz covariance and parity then fix its form,
\begin{equation}\label{eq:GammaFA}
    (\Gamma_{FA})^{ab}_{\alpha\beta \  \mu}(k)=\delta^{ab}\left(k_{\alpha}\eta_{\beta\mu}-k_{\beta}\eta_{\alpha\mu}\right)\Pi_{FA}(k^2),
\end{equation}
which vanishes at $k=0$ unless $\Pi_{FA}$ is as singular as $1/k$. At tree level $\Pi_{FA}$ is a constant. At any finite order of the expansion the gluon lines are massive, and a 1PI function has no one-particle poles, so the only singularities at $k=0$ are logarithms from massless ghost pairs. Since $\Gamma_{FF}$ is a constant at tree level, $\Gamma_{FF}^{-1}$ is regular at $k=0$, and the second term in Eq.~\eqref{eq:schur} vanishes like $k^2$, up to logarithms. Hence $\Delta^{-1}(0)=\Gamma_{AA}(0)$ to all orders of the expansion: the graphs with external auxiliary-field legs drop out, as the one-loop ghost loop does.
This is a practical advantage of the first-order formulation, since an entire class of graphs can be ignored when computing $\Delta^{-1}(0)$. The auxiliary field still contributes to $\Gamma_{AA}(0)$, through the propagators $\langle FA\rangle$ and $\langle FF\rangle$ inside the loops.

Thus, the sum of the constant graphs is
\begin{equation}\label{eq:sumcg}
    \Pi (0)=\Pi_{4b} (0) + \Pi_{4c} (0) + \Pi_{4h} (0) + \Pi_{4f+4g} (0) = -\frac{\alpha }{4}m^{2},
\end{equation}
where $ \alpha \equiv 3 C_{A} g^{2} /(16 \pi^{2}) = 3 \mathcal{C} $.

In the second-order formulation, the sum of the constant graphs at the same order
is $-5 \alpha  m^{2}/8$. The two results are not expected to
coincide. Since the first-order Lagrangian has no quartic vertex, its minimal
approximation does not include the double-crossed tadpole, and gives the same result as
the screened Dyson--Schwinger expansion of Ref.~\cite{Siringo:2022hmf}. 
The
double-crossed tadpole contributes $-3 \alpha m^{2}/8$, and removing it
from the second-order result gives Eq.~\eqref{eq:sumcg}. Note that the two formulations remain
equivalent as quantum theories; what changes is the set of graphs kept at a given
order. In what follows we adopt, in each formulation, the minimal approximation as
usually defined, so that both results are obtained at the same order.

Using these results in the dressed propagators, we find
\begin{equation}\label{eq:fullD}
    \Delta^{-1}(p) = p^{2} + \frac{\alpha }{4} m^{2}  - [ \Pi (p) - \Pi (0)]
\end{equation}
and
\begin{equation}\label{eq:fullG}
    \mathcal{G}^{-1}(p) = -p^{2} - \Sigma (p).
\end{equation}

\subsection{One-loop propagators}
In this subsection we compute the diagrams of Fig.~\ref{fig:doubleexp} at finite momentum. The results are
given in Euclidean space, so that they can be compared directly with the lattice data.
We use the dimensionless variable $s = p^{2}/m^{2}$ and the definitions
\begin{subequations}\label{eq:Ldefs}
\begin{align}
    \Lambda_\epsilon(\mu) &\equiv \frac{1}{\epsilon} + \log\frac{\mu^{2}}{m^{2}},
    \label{eq:Leps} \\
    L_{0}(s) &\equiv \frac{(s+1)^{3}}{s^{2}}\log(s+1), \label{eq:L0} \\
    L_{1}(s) &\equiv \sqrt{\frac{4+s}{s}}
      \log\frac{\sqrt{4+s}-\sqrt{s}}{\sqrt{4+s}+\sqrt{s}} . \label{eq:L1}
\end{align}
\end{subequations}
The logarithm of the scale is kept together with the pole in $\Lambda_\epsilon(\mu)$,
since both come from the expansion of $(\mu^{2}/m^{2})^{\epsilon}/\epsilon$ and
only their sum is removed by the counterterm. The finite part defined in this way does not depend on $\mu$.

We begin with the ghost self-energy of Fig.~\ref{fig:ghostdoubleexp}. The uncrossed graph gives
\begin{equation}\label{eq:diag5a}
    \Sigma_{0} (p) = -\frac{\alpha p^{2}}{12}
    \left[3\Lambda_\epsilon(\mu) + 5 + \frac{1}{s} + s\log s - L_{0}(s)\right],
\end{equation}
so that its divergent and finite parts are
\begin{equation}\label{eq:parts}
    \Sigma_{0}^{\mathrm{div}} = -\frac{\alpha p^{2}}{4}\Lambda_\epsilon(\mu)
    \quad \text{and} \quad
    \Sigma_{0}^{\mathrm{fin}}(p) = \frac{\alpha p^{2}}{12}\left[
   L_{0}(s) - \frac{1}{s} - s\log s - 5\right].
\end{equation}
The divergent part is the standard one-loop result of Yang--Mills theory: the screening
does not change the ultraviolet sector of the first-order theory, as in
the second-order formulation.

We now turn to the gluon polarization.
The diagram of Fig.~\ref{fig:doubleexp}(a) is the ghost
loop, those of Figs.~\ref{fig:doubleexp}(b) and~\ref{fig:doubleexp}(c) have two external gauge-field legs, and
those of Figs.~\ref{fig:doubleexp}(d) and~\ref{fig:doubleexp}(e) are the contributions of the
${{F}}A$ and ${{F}}{{F}}$ self-energies, respectively (for more details, see Appendix~\ref{sec:OLMD}).
The divergent parts of these diagrams are given in Table~\ref{tab:poldiv}.

The divergences of the diagrams of Figs.~\ref{fig:doubleexp}(d) and~\ref{fig:doubleexp}(e) are proportional to $p^{2}$, with no $m^{2}$ term. The
graphs with external auxiliary-field legs therefore give no mass divergence, in
agreement with the argument of Sec.~\ref{sec:Cdiag}: every contribution with an external
${{F}}^{a}_{\mu\nu}$ leg has at least one factor of the ${{F}}A$ mixing, which
is linear in the external momentum.

\begin{table}[t]
\centering
\caption{Divergent parts of the one-loop diagrams of Fig.~\ref{fig:doubleexp}, in units
of $\Lambda_{\epsilon}(\mu)$, with $s = p^{2}/m^{2}$.}
\label{tab:poldiv}
\setlength{\tabcolsep}{12pt}
\begin{tabular}{lc}
\toprule
\toprule
Diagram of Fig.~\ref{fig:doubleexp} &  $\Pi^{\mathrm{div}} (p)/\Lambda_{\epsilon}(\mu)$ \\
\midrule
(a) & $\dfrac{\alpha p^{2} }{36}$     \\[0.2cm]
(b) & $-\dfrac{\alpha m^{2}}{12}(s+6)$ \\[0.2cm]
(c) & $\dfrac{\alpha m^{2}}{36}(4s+9)$ \\[0.2cm]
(d) & $\dfrac{\alpha p^{2} }{2}$     \\[0.2cm]
(e) & $\dfrac{\alpha p^{2} }{6}$     \\
\bottomrule
\bottomrule
\end{tabular}
\end{table}

The divergent part of the uncrossed gluon self-energy is the sum of the entries of this table,
\begin{equation}\label{eq:div4}
    \Pi_{0}^{\mathrm{div}} =  \alpha \left(\frac{13}{18} p^{2} - \frac{1}{4} m^{2} \right) \Lambda_{\epsilon}(\mu).
\end{equation}
The crossed diagrams cancel the mass divergence and do not change the term proportional to $p^{2}$. Thus, the divergent parts of the gluon and ghost self-energies are the same as in the massless theory, and the screened massive theory can be renormalized with the same procedure used in Yang--Mills theory.

As we have seen in Sec.~\ref{sec:renorm}, at one loop these divergences are absorbed by a multiplicative rescaling of the gauge and ghost fields with the factors $Z_{A}$ and $\widetilde Z_{3}$, while the auxiliary field is not renormalized. From Eqs.~\eqref{eq:parts} and~\eqref{eq:div4} we find, in the Landau gauge,
\begin{equation}\label{eq:55}
\begin{split}
    Z_{A} &= 1 + \frac{13\alpha}{18\epsilon}
    = 1 + \frac{13}{6}\frac{g^{2} C_{A} }{16\pi^{2}}\frac{1}{\epsilon} , \\
    \widetilde Z_{3} &= 1 + \frac{\alpha}{4\epsilon}
    = 1 + \frac{3}{4}\frac{g^{2} C_{A} }{16\pi^{2}}\frac{1}{\epsilon} ,
\end{split}
\end{equation}
which agree with Eq.~\eqref{eq:renZfactors} for $\xi=0$. Thus, the screened massive theory in first-order form has the same ultraviolet behavior as the standard theory at one loop.

Summing the finite parts of the diagrams of Figs.~\ref{fig:doubleexp}(a)--(e), given in Appendix~\ref{sec:OLMD}, we find
\begin{equation}\label{eq:sumPi}
    \Pi_{0}^{\mathrm{fin}}(p) =
    \frac{\alpha p^{2}}{36}\left[
        \frac{121s^{2}-189s+3}{3s^{2} }
  + \frac{s^{2}-2}{2}\log s
  -\frac{s^{2}-10s+1}{s}L_{0}(s)
  - \frac{(s+4)(s^{2}-20s+12)}{2s}L_{1}(s)
\right].
\end{equation}

To complete the SME, we must add the crossed diagrams in both self-energies.
Using Eq.~\eqref{eq:sigmatot}, we find that the finite part of the ghost self-energy is
\begin{equation}\label{eq:totalghost}
    \Sigma^{\mathrm{fin}}(p) = \alpha p^{2} {\left [ G(s) - \frac{2}{3} \right ]}
\end{equation}
and, similarly, for the gluon self-energy,
\begin{equation}\label{eq:totalgluon}
\Pi^{\mathrm{fin}}(p)-\Pi^{\mathrm{fin}}(0)=\left(1+s\frac{\partial}{\partial s}\right)\Pi_{0}^{\mathrm{fin}}(p)+\frac{13}{18}\alpha p^{2}=-\alpha p^{2}\left[F^{(1)}(s)-\frac{1}{4s}-\frac{199}{108}\right],
\end{equation}
where the term $13\alpha p^{2}/18$ is the finite part of the crossed graphs that comes from the derivative of $\log(\mu^{2}/m^{2})$ in the divergent part $Ap^{2}\Lambda_\epsilon(\mu)$, see Eq.~\eqref{eq:appcrossed}. The functions $F^{(1)}(s)$ and $G(s)$ are given in Appendix~\ref{sec:OLMD}.

Our result can be compared directly with Ref.~\cite{Siringo:2015wtx}, which uses the
second-order formulation. The function $F(s)$ of Ref.~\cite{Siringo:2015wtx} is related
to ours by $F(s) \equiv F^{(2)}(s) =F^{(1)}(s)+3/(8s)$. The extra term comes from the double-crossed
tadpole: this graph does not depend on the external momentum and adds the constant
$-3\alpha m^2/8$ to $\Pi(p)$, which appears as a term proportional to $1/s$ in the
dressing function. The constant term in Eq.~\eqref{eq:totalgluon} is also not the same
as in Eq.~(54) of Ref.~\cite{Siringo:2015wtx}. This is a different convention for
the finite parts, and it only changes the constant part of $F(s)$.

\section{Universal dressing functions}\label{sec:scaling}
Let us introduce the dressing functions 
\begin{equation}\label{eq:dressing}
    J (p ) = - p^{2} \mathcal{G} (p) \quad \text{and} \quad \zeta (p) = p^{2} \Delta (p)
\end{equation}
for the ghost and the gauge field, respectively.
By renormalizing the first-order theory at one-loop order, we obtain the following finite results  
\begin{subequations}\label{eq:finitedressing}
    \begin{align}\label{eq:JinvzetaInv}
        J^{-1}(s) ={}& 1 + \alpha {\left [ G (s) - \frac{2}{3} - \frac{1}{4} \log \frac{\mu^{2}}{m^{2}}\right ]}, \\ \label{eq:zeta}
        \zeta^{-1} (s) ={}&1 + \alpha {\left [ F^{(1)}(s) - \frac{199}{108} - \frac{13}{18} \log \frac{\mu^{2}}{m^{2}}\right ]} .
    \end{align}
\end{subequations}
The ghost dressing function coincides with Eq.~(57) of
Ref.~\cite{Siringo:2015wtx}, as it must, since the ghost sector is the same in both
formulations. The gluon dressing function differs through
$F^{(1)}(s) = F(s) - 3/(8s)$, where $F(s)$ is Siringo's function (defined in Appendix~\ref{sec:OLMD}). The constant value in Eq.~\eqref{eq:zeta} depends on the renormalization and regularization scheme. In the infrared, $F^{(1)}(s)\to 1/(4s)$, which
gives $\Delta^{-1}(0) = \alpha m^2/4$ in agreement with Eq.~\eqref{eq:sumcg},
instead of $5\alpha m^2/8$. As discussed in Sec.~\ref{sec:screened}, the difference comes from the double-crossed tadpole, which has no counterpart in the first-order minimal approximation~\cite{Siringo:2022hmf}.

Meanwhile, in the UV, both functions reduce to the familiar one-loop running:
\begin{subequations}\label{eq:UVlim}
\begin{align}
[\alpha J(p)]^{-1}
={}& [\alpha J(\mu)]^{-1} +\frac{1}{4}\log\frac{p^{2}}{\mu^{2}},
\label{eq:UVJ}\\
[\alpha \zeta(p)]^{-1}
={}& [\alpha \zeta(\mu)]^{-1} + \frac{13}{18}\log\frac{p^{2}}{\mu^{2}},
\label{eq:UVzeta}
\end{align}
\end{subequations}
with coefficients fixed by $\widetilde{Z}_{3}$ and $Z_{A}$, respectively.

The constants $-2/3$ and $-199/108$ in Eq.~\eqref{eq:finitedressing} depend on how the
finite parts are treated and should not be given any physical significance;
only the momentum dependence is meaningful. It is therefore more convenient to
subtract at an arbitrary point $s_0=\mu^2/m^2$ and to keep the full one-loop
functions: 
\begin{subequations}\label{eq:general}
\begin{align}
[\alpha J(s)]^{-1}
={}& [\alpha J(s_{0})]^{-1} + G(s) - G(s_{0}),\label{eq:genJ}\\
[\alpha \zeta(s)]^{-1}
={}& [\alpha \zeta(s_{0})]^{-1} + F^{(1)}(s) - F^{(1)}(s_{0}),\label{eq:genzeta}
\end{align}
\end{subequations}
which reduce to Eq.~\eqref{eq:UVlim} in the UV limit.

Since the dressing functions of the first- and second-order formulations share the same structure, they also share the same scaling property found by Siringo~\cite{Siringo:2015wtx}, and we may write
\begin{subequations}\label{eq:general2}
\begin{align}
    [Z_J J(s)]^{-1}
    ={}& G(s) + G_{0},\label{eq:genJ2}\\
    [Z_\zeta \zeta(s)]^{-1}
    ={}& F^{(1)}(s) + F_{0}.\label{eq:genzeta2}
\end{align}
\end{subequations}
Up to the multiplicative constants $Z_J$ and $Z_\zeta$, the inverse dressing functions are therefore given by the parameter-free functions $G(s)$ and $F^{(1)}(s)$, shifted by the additive constants $G_{0}$ and $F_{0}$. These constants depend on the renormalized coupling $\alpha$, on the subtraction point $s_{0}$ and on the normalization of the corresponding dressing function.

The difference $3/(8s)$ between $F^{(1)}(s)$ and $F(s)$ depends on the
momentum and cannot be absorbed in $F_0$. The minimal approximations of the two
formulations therefore predict different shapes for the gluon dressing function in
the infrared, even though the two theories are equivalent. 
For this reason the constants obtained in Ref.~\cite{Siringo:2015wtx} for the
second-order case cannot be carried over, and the parameters $m$, $Z_\zeta$ and $F_0$
must be reevaluated in the first-order formulation. Since $m$ is the same for the gluon and the ghost, this also holds for $Z_J$ and $G_0$.

\begin{figure*}[t]
    \centering
    \includegraphics[width=0.6\textwidth]{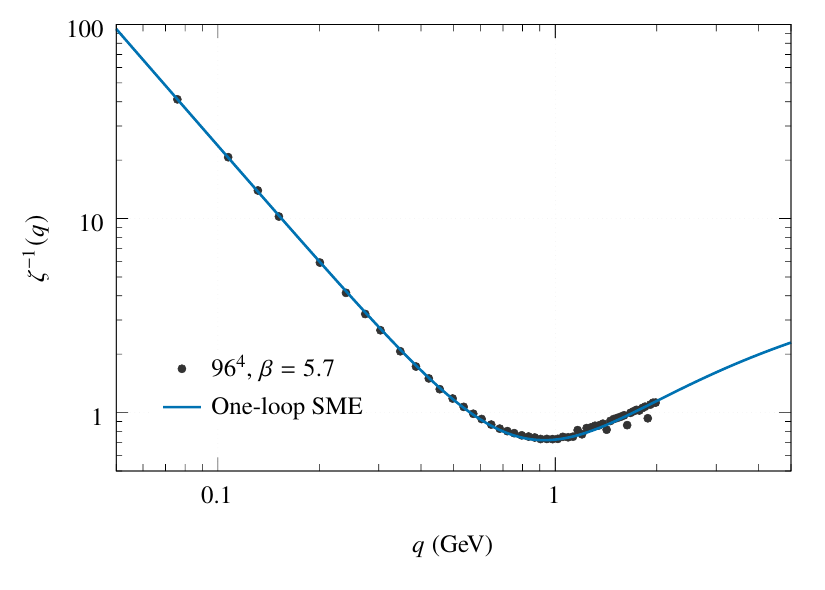}
\caption{Inverse gluon dressing function $\zeta^{-1}(q)$ for $\mathop{\mathrm{SU}}{(3)}$. The points are
the lattice data of Ref.~\cite{Bogolubsky:2009dc} ($96^4$, $\beta=5.70$), extracted from
Fig.~2 of that reference and rescaled by the multiplicative constant $Z_\zeta^{-1}$. The solid line is the one-loop result of the screened massive
expansion in the first-order formulation, $F^{(1)}(q^2/m^2)+F_0$, with the parameters~\eqref{eq:gluonpar} (mass parameter $m = 0.973$~GeV).}
\label{fig:zetainv}
\end{figure*}
Note that the mass $m$ is a phenomenological parameter, and we can extract it from the
lattice. We consider the $\mathop{\mathrm{SU}}{(3)}$ Yang--Mills theory and use the data of
Ref.~\cite{Bogolubsky:2009dc} at $\beta=6/g_0^2=5.70$ on a $96^4$ lattice. First, we use
the inverse gluon dressing function $\zeta^{-1}(q)$ to fix the energy scale. By fitting
Eq.~\eqref{eq:genzeta2} with the universal function $F^{(1)}(s)$ to the lattice data (rescaled by $Z_{\zeta}^{-1}$) for
$q\le 2$~GeV, as depicted in Fig.~\ref{fig:zetainv}, we find $m=0.973$~GeV. The parameters that fit the rescaled data are
\begin{equation}\label{eq:gluonpar}
    F_0=-1.031 \quad \text{and} \quad Z_\zeta=0.424.
\end{equation}

\begin{figure*}[t]
    \includegraphics[width=0.6\textwidth]{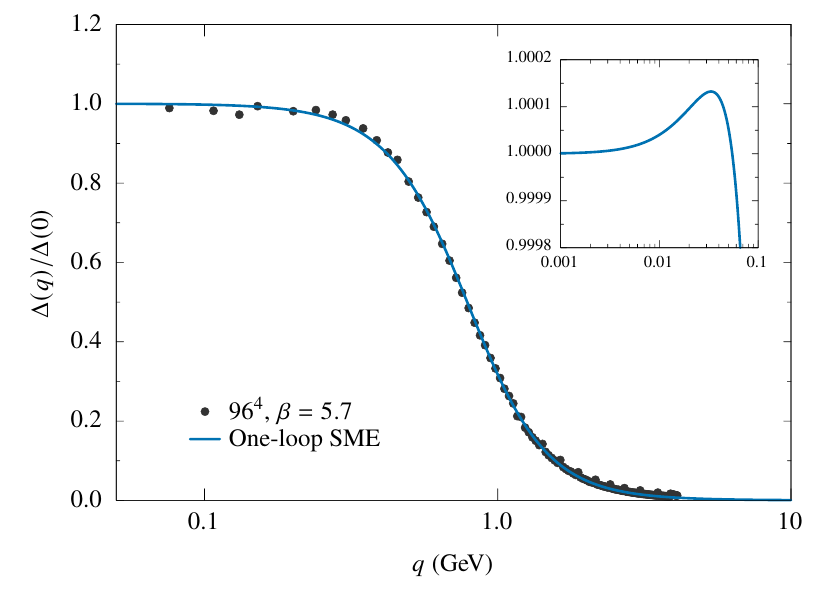}
    \caption{Gluon propagator $\Delta(q)$ for $\mathop{\mathrm{SU}}{(3)}$, normalized to its value at zero momentum. The points are the lattice data of Ref.~\cite{Bogolubsky:2009dc} ($96^4$, $\beta=5.70$), and the solid line is the one-loop screened massive expansion in the first-order formulation with the same parameters as in Fig.~\ref{fig:zetainv}. Data and curve are divided by the one-loop value of $\Delta(0) \approx 10 $~GeV$^{-2}$. 
The inset shows the deep-infrared region on an enlarged scale: the one-loop propagator has a small maximum at $q\approx30$--$40$~MeV, so it is not a monotonic function of $q$, which signals the violation of reflection positivity~\cite{Cucchieri:2004mf} (see Sec.~\ref{sec:RP}).}
\label{fig:gluonprop}
\end{figure*}
In Fig.~\ref{fig:gluonprop}, we show the normalized gluon propagator for the $\mathop{\mathrm{SU}}{(3)}$
YM theory. It saturates at zero momentum, and in the UV it decreases as $1/q^2$, as
expected for a massless particle. The SME at one-loop order describes the lattice data
very well over the whole range of momenta available, up to $q\approx 2$~GeV. In the
inset, we show that in the deep-infrared region, 
the gluon propagator has a small maximum, so that it is not a monotonic function of
the momentum. A propagator with this property violates reflection
positivity~\cite{Cucchieri:2004mf}, which means that the transverse gluon cannot be
interpreted as a physical asymptotic state. This is usually taken as an indication of gluon confinement.

\begin{figure*}[t]
    \includegraphics[width=0.60\textwidth]{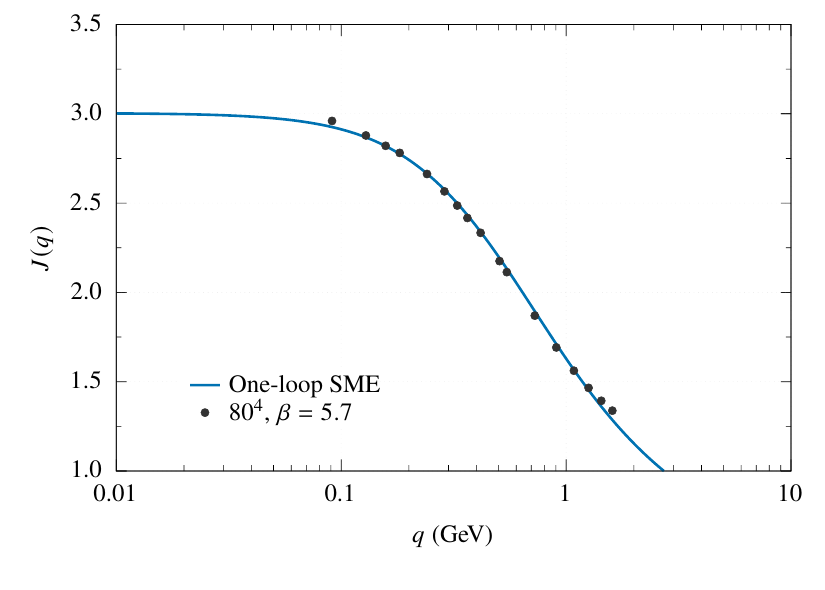}
    \caption{Ghost dressing function $J(q)$ for $\mathop{\mathrm{SU}}{(3)}$. The points are the lattice data
of Ref.~\cite{Bogolubsky:2009dc} ($80^4$, $\beta=5.70$), extracted from Fig.~4 of that
reference and rescaled by the multiplicative constant $Z_J$. The solid line is the one-loop result of the first-order
screened massive expansion, $[G(q^2/m^2)+G_0]^{-1}$, with the parameters~\eqref{eq:ghostpar} (mass scale $m=0.973$~GeV).}
\label{fig:ghost}
\end{figure*}

Now, in order to fix the remaining parameters, we consider the lattice data for the
ghost dressing function of Ref.~\cite{Bogolubsky:2009dc} at $\beta=5.70$ on an $80^4$ lattice. Keeping the energy scale $m=0.973$~GeV obtained from the gluon, we fit the universal function $[G(s)+G_0]^{-1}$ to the lattice data (rescaled by $ Z_{J}$), as
depicted in Fig.~\ref{fig:ghost}, and find
\begin{equation}\label{eq:ghostpar}
    G_0=0.124\quad \text{and} \quad Z_J=0.858.
\end{equation}
Since the ghost data are available only on lattices up to $80^4$, we use a different
lattice size than for the gluon. Finite-volume effects at these sizes are small, except
at the lowest momenta~\cite{Bogolubsky:2009dc}. 

In Fig.~\ref{fig:ghost}, the ghost dressing function approaches a constant as $q\to0$. The ghost propagator therefore behaves as $\sim 1/q^2$ in
the infrared, so the ghost remains massless, in contrast with the gluon, whose propagator is finite at $q=0$.

The lattice data of Ref.~\cite{Bogolubsky:2009dc} are not renormalized. This affects only their overall normalization, which is absorbed in $Z_J$ and $Z_\zeta$. The full set of parameters of the first-order fit is then
\begin{equation}
    m = 0.97316~\mathrm{GeV}, \qquad F_{0} = -1.03122, \qquad Z_{\zeta} = 0.42399, \qquad G_{0} = 0.12460, \qquad Z_{J} = 0.85773.
\label{eq:FOpar}
\end{equation}

For comparison, we repeated the same fit with the second-order function $F^{(2)}(s)$ and found
\begin{equation} 
    m^{(2)} = 0.716~\mathrm{GeV}, \qquad F_{0}^{(2)} = -1.059, \qquad Z_{\zeta}^{(2)} = 0.314, \qquad G_{0}^{(2)} = 0.229, \qquad Z_{J}^{(2)} = 0.640,
\label{eq:SOpar}
\end{equation}
in agreement with Ref.~\cite{Siringo:2015wtx}. The two formulations describe the gluon equally well. 
In both formulations, the gluon dressing function is reproduced with a mean relative deviation of about $2\%$ for $q^{2}\le4$~GeV$^{2}$. The ghost dressing function is reproduced with a mean relative deviation of about $1\%$ in the same range.

Note that the two values of energy scale $m$ are quite different. This is expected, since $m$ is not a physical mass but the scale parameter around which the expansion is organized. 
On the other hand, both fits give the same zero-momentum propagator, \begin{equation} \sqrt{\Delta^{-1}(0)} =(Z_\zeta /4 )^{1/2}m \approx (5 Z_\zeta^{(2)}/8 )^{1/2} m^{(2)} = 317~\text{ MeV},
\end{equation}
so that the screening mass is the same in both formulations (in the normalization of the data).
A more interesting comparison may be given by the poles of the gluon propagator, which are gauge independent~\cite{Siringo:2018uho}. 
Continuing the fitted inverse dressing functions to complex momenta, we find in each formulation a pair of complex-conjugate poles, $p_M = M \pm i\gamma$ in the notation of Ref.~\cite{Siringo:2018uho}, with
\begin{equation}\label{eq:resultspole}
M = 0.662~\mathrm{GeV}, \quad \gamma = 0.490~\mathrm{GeV}
\qquad \text{and} \qquad
M^{(2)} = 0.614~\mathrm{GeV}, \quad \gamma^{(2)} = 0.474~\mathrm{GeV},
\end{equation}
in first and second order, respectively.
Although there is a large discrepancy in the unphysical parameter $m$, the poles of the gluon propagator in the two formulations are close: $M$ differs by $8\%$ and $\gamma$ by $3\%$, while $m$ differs by $36\%$.\footnote{With the second-order parameters of the $\beta=6.0$ fit of Sec.~\ref{sec:RP}, the poles are at $M=0.585$~GeV and $\gamma=0.376$~GeV, in agreement with $M=0.581$~GeV and $\gamma=0.375$~GeV found in Ref.~\cite{Siringo:2018uho} with very similar parameters.}

The fitted propagators can now be used to compute other quantities that can be compared with the lattice. 
In the next two subsections we consider the Taylor coupling, which combines the gluon and ghost propagators, and the Schwinger function, which shows that the gluon propagator violates reflection positivity.

\subsection{Taylor coupling} \label{sec:taylor}

Since the ghost-gluon vertex is not renormalized ($ \widetilde Z_{1} = 1$) in the Landau gauge~\cite{Taylor:1971ff}, the product $g^2 J^2(q) \zeta(q)$ is renormalization-group invariant, and it can be used to define a running coupling. This is the Taylor coupling~\cite{vonSmekal:2009ae},
\begin{equation}
\alpha_s(q) = \frac{g_0^2}{4\pi} J^2(q) \zeta(q),
\label{eq:Taylor}
\end{equation}
where $g_0^2 = 6/\beta$ is the bare lattice coupling. This definition assumes that the ghost-gluon vertex is close to its tree-level value, which is supported by lattice calculations~\cite{Ilgenfritz:2006he,Cucchieri:2006tf,Cucchieri:2008qm, Brito:2026sdr}. 

Since the lattice data of Ref.~\cite{Bogolubsky:2009dc} are not renormalized, the most natural choice is to use the bare lattice coupling $g_0^2 = 6/\beta$ together with the bare dressing functions. The coupling is then
\begin{equation}
\alpha_s(q) = \frac{g_0^2}{4\pi} \frac{1}{Z_\zeta Z_J^2}\frac{1}{ [F^{(1)}(s) + F_0]}\frac{1}{[G(s) + G_0]^2},
\label{eq:alphaabs}
\end{equation}
and it is completely fixed by the parameters~(\ref{eq:FOpar}), without any further normalization. 

\begin{figure*}[ht]
{\includegraphics[width=0.6\textwidth]{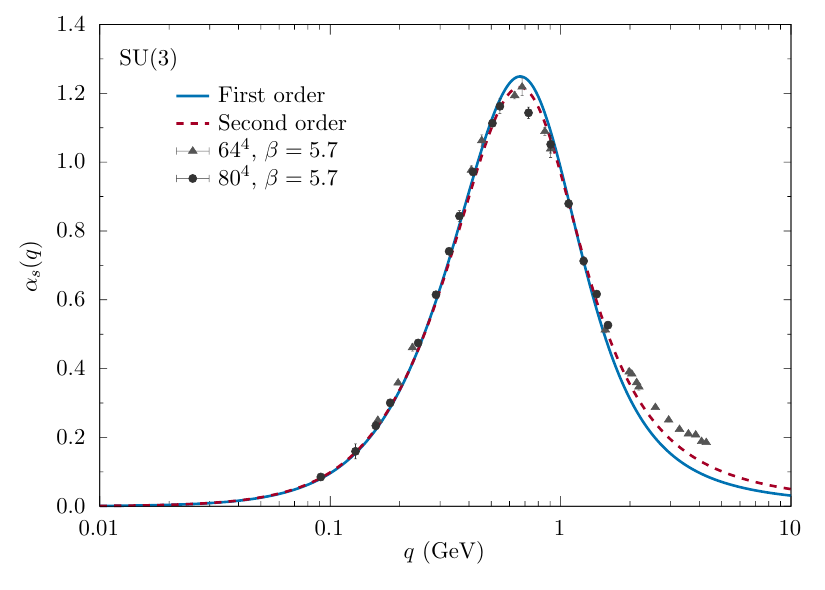}}
\caption{Running coupling $\alpha_s(q)$ in the Taylor scheme. Lattice data for $\mathrm{SU}(3)$ at $\beta=5.7$ on $64^4$ (triangles) and $80^4$ (dots) lattices are from Ref.~\cite{Bogolubsky:2009dc}. Solid line: one-loop screened massive expansion in the first-order formulation, with the parameters~(\ref{eq:FOpar}); dashed line: second-order formulation~\cite{Siringo:2015wtx}, with the parameters~(\ref{eq:SOpar}). Both curves use the bare lattice coupling $g_0^2=6/\beta$, and no parameter is fitted to the coupling itself.}
\label{fig:IRcoupling}
\end{figure*}

In Fig.~\ref{fig:IRcoupling}, we compare Eq.~(\ref{eq:alphaabs}) with the lattice data at $\beta=5.7$ on the $64^4$ and $80^4$ lattices~\cite{Bogolubsky:2009dc}.
We have considered both formulations of $\mathop{\mathrm{SU}}{(3)}$ Yang--Mills by using the parameters in Eqs.~\eqref{eq:FOpar} and~\eqref{eq:SOpar}.
In both cases the maximum is slightly higher than on the lattice. This deviation has two sources. 
First, the gluon data we used are from the $96^4$ lattice, while the lattice coupling is computed on the $64^4$ and $80^4$ ones.
Second, in the region $0.5 \lesssim q \lesssim 0.9$~GeV the SME slightly overestimates both dressing functions.

We see that above $q = 1.5$~GeV the one-loop curves fall below the lattice data. In this region, the fixed-coupling expansion is no longer reliable, since the logarithms are not resummed: the product $\zeta J^2$ of the one-loop dressing functions decreases as $1/\log^3 q^2$, instead of $1/\log q^2$ as required by the renormalization group. 
This can be addressed by the renormalization-group improvement of the SME, which is discussed in Ref.~\cite{Comitini:2020ozt}.
We also note that at low momenta the coupling vanishes as $\alpha_s(q) \propto q^2$, since the gluon propagator saturates while the ghost dressing function stays finite, in agreement with the decoupling behavior found on the lattice~\cite{Cucchieri:2007rg, Bogolubsky:2009dc} and supported by the decoupling solution of the Dyson--Schwinger equations obtained in Refs.~\cite{Aguilar:2008xm, Boucaud:2008ky}.

This normalization involves no free parameter: the overall constant of the coupling is fixed by the bare lattice coupling $g_0^2 = 6/\beta$ together with the constants $Z_\zeta$ and $Z_J$ obtained from the fits of the dressing functions. It is equivalent to the renormalization condition $\alpha_s(\mu_0) = \alpha_s^{\rm lat}(\mu_0)$ used in Ref.~\cite{Siringo:2015wtx}, with $\mu_0$ at one of the two points where our curve meets the lattice data, $\mu_0 \approx 0.45$ or $1.2$~GeV, but it does not require any choice of $\mu_0$. 

\subsection{Reflection positivity} \label{sec:RP}

A signal of the violation of reflection positivity of the gluon propagator is given by the Schwinger function~\cite{Cornwall:2013zra}
\begin{equation}\label{eq:SFunc}
C(t)=\frac{1}{\pi}\int_{0}^{\infty}dp\,\cos(pt)\,\Delta(p^{2}).
\end{equation}
If the spectral density were positive~\cite{Osterwalder:1973dx}, the propagator and the Schwinger function would be~\cite{Cornwall:2013zra}
\begin{equation}
\Delta(p^{2})=\int_{0}^{\infty}dM^{2}\,\frac{\rho(M^{2})}{p^{2}+M^{2}},\qquad
C(t)=\int_{0}^{\infty}dM\,\rho(M^{2})\,e^{-Mt},
\label{eq:KL}
\end{equation}
so that $C(t)$ would be positive for all $t$, and $\Delta(p^{2})$ would be a decreasing function of $p^{2}$, since
\begin{equation}\label{eq:dDdp2}
\frac{d\Delta(p^{2})}{dp^{2}}=-\int_{0}^{\infty}dM^{2}\,\frac{\rho(M^{2})}{\left(p^{2}+M^{2}\right)^{2}}<0 .
\end{equation}
Therefore, both a maximum of the propagator at nonzero momentum and negative values of $C(t)$ show that $\rho(M^{2})$ must be negative for some $M^{2}$, which corresponds to the violation of reflection positivity.

The two features are also related directly, without using the spectral representation. Inverting Eq.~\eqref{eq:SFunc}, we have
\begin{equation}\label{eq:Dfromc}
\Delta(p^{2})=2\int_0^\infty dt\cos(pt)C(t),
\end{equation}
so that
\begin{equation}\label{eq:Dmax}
\Delta(0)-\Delta(p^{2})=4\int_0^\infty dt\sin^2\left(\frac{pt}{2}\right)C(t).
\end{equation}
If $C(t)\geq0$ for all $t$, Eq.~\eqref{eq:Dmax} implies $\Delta(p^{2})\leq\Delta(0)$ for all $p$. A propagator that grows from $p=0$ to a maximum at $p_{\max}>0$ therefore requires $C(t)<0$ for some $t$. In the SME both features have the same origin. At small $s$, the inverse propagator is
\begin{equation}\label{eq:Dinvsmall}
\Delta^{-1}(p^{2})\simeq Z_\zeta m^{2}\left[c_0+s\left(F_0+\frac{257}{216}\right)+\frac{s\ln s}{36}+\mathcal{O}(s^{2}\ln s)\right],
\end{equation}
with $c_0=1/4$ in first order and $c_0=5/8$ in second order, so that $\Delta(0)=1/(c_0Z_\zeta m^2)$. The nonanalytic term $s\ln s/36$ comes from the massless ghost loop, since the loops with screened lines are analytic at $p^2=0$, and it is the same in both formulations. This term makes the slope of $\Delta^{-1}$ diverge for $s\to0$, so that $\Delta$ grows from $p=0$ and has a maximum at
\begin{equation}\label{eq:pmax}
p_{\max} \simeq m\exp\left[-\frac{1}{2}-18\left(F_0+\frac{257}{216}\right)\right],
\end{equation}
which depends exponentially on $F_0$. The Fourier transform of the same term gives the long-time behavior
\begin{equation}\label{eq:Ctail}
C(t \to \infty)\simeq-\frac{\Delta(0)}{18c_0m^{2}t^{3}},
\end{equation}
which is negative for all values of the parameters.

With the parameters of Eqs.~(\ref{eq:FOpar}) and~(\ref{eq:SOpar}), fitted to the $\beta=5.70$ data, Eq.~\eqref{eq:pmax} gives $p_{\max}\approx34$~MeV in first order and $p_{\max}\approx41$~MeV in second order (see the inset in Fig.~\ref{fig:gluonprop}), in agreement with the exact position of the maximum within $5\%$. The maximum exceeds $\Delta(0)$ by only about $10^{-4}$ of its value and lies at very low momentum, where lattice data are not available. The Schwinger function gives a much clearer signal: $C(t)$ becomes negative at $t\approx0.90$~fm in both formulations, which shows that the gluon propagator violates reflection positivity, as found on the lattice~\cite{Cucchieri:2004mf,Dudal:2013yva} and in the second-order SME, where the propagator has a pair of complex conjugate poles~\cite{Siringo:2022dzm}.

\subsubsection{Lattice}
A direct comparison with the lattice requires the lattice Schwinger function, which is available for $\mathrm{SU}(3)$ only at $\beta=6.0$, on an $80^{4}$ lattice~\cite{Silva:2013foa}. 
For this comparison we therefore fit Eq.~\eqref{eq:genzeta2} to the gluon propagator of the same lattice, renormalized at $\mu=4$~GeV, taken from Fig.~1 of Ref.~\cite{Duarte:2016iko}, which gives
\begin{subequations}\label{eq:par60}
\begin{equation}
\begin{aligned}
\tilde m       &= 0.893(2)~\text{GeV}, & \tilde F_0       &= -0.866(8),  &\tilde Z_\zeta       &= 0.498(4),\\
\tilde m^{(2)} &= 0.660(2)~\text{GeV}, & \tilde F_0^{(2)} &= -0.872(14), & \tilde Z_\zeta^{(2)} &= 0.374(4);
\end{aligned}
\end{equation}
\end{subequations}
in first and second order, respectively, where the tilde denotes the parameters of the $\beta=6.0$ fits. 
These parameters are obtained by a $\chi^2$ fit with the lattice errors, with $\chi^2/\mathrm{dof}=1.41$ in first order and $2.17$ in second order.
Since these lattice data are renormalized in the MOM scheme at $\mu=4$~GeV, $\tilde Z_\zeta$ is not comparable with the value of $Z_\zeta$ in Eq.~\eqref{eq:FOpar}.

\begin{figure*}[t]
  \centering
  \includegraphics[width=0.6\textwidth]{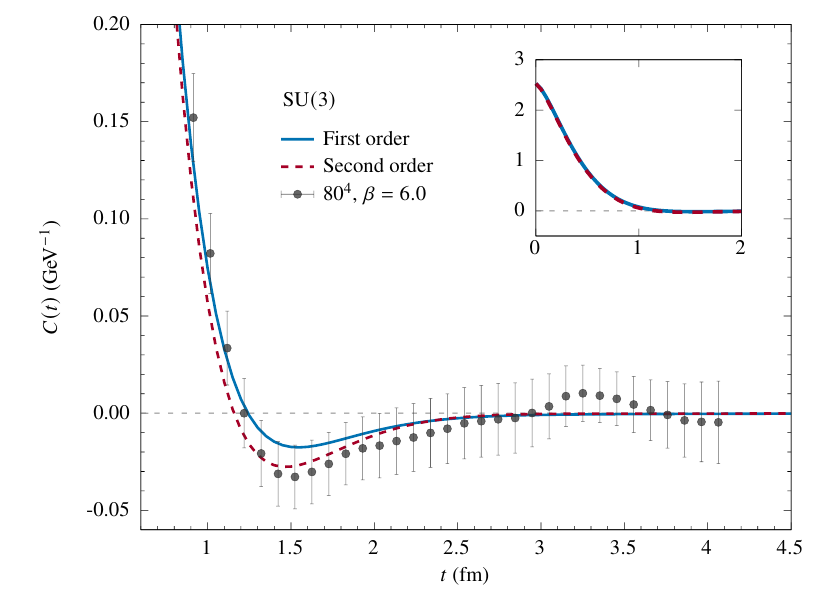}
  \caption{Gluon Schwinger function $C(t)$ from the one-loop SME in first order (solid) and second order (dashed), with the parameters~\eqref{eq:par60} of the fits to the $\beta=6.0$ gluon propagator~\cite{Duarte:2016iko}, compared with the $\mathop{\mathrm{SU}}{(3)}$ lattice data of Ref.~\cite{Silva:2013foa} ($80^4$, $\beta=6.0$). The lattice data are converted to the MOM scheme at $\mu=4$~GeV; no free normalization is used. The inset shows the overall form of the Schwinger function for $0\leq t\leq2$~fm, with $C(0)\approx 2.5$~GeV$^{-1}$.}
\label{fig:schwinger}
\end{figure*}
We then compare the two Schwinger functions, see Fig.~\ref{fig:schwinger}.\footnote{Since the gluon propagator is defined up to a multiplicative renormalization, the lattice $C(t)$ is converted to the MOM scheme at $\mu=4$~GeV, in which the lattice propagator used in our fit is renormalized, with the renormalization constant and lattice spacing of Ref.~\cite{Oliveira:2012eh}; the position of the zero and the sign of $C(t)$ do not depend on this choice.} The SME function changes sign at $t\approx1.24$~fm in first order and $t\approx1.16$~fm in second order\footnote{In second order, this agrees with the value $t\simeq5.8$~GeV$^{-1}\simeq1.14$~fm found in Ref.~\cite{Siringo:2018uho} in the Landau gauge with $ \mu=4.317$~GeV, where $F_0=-0.876$ is fixed by the gauge-parameter independence of the poles and $m=0.656$~GeV by the lattice data, very close to our second-order parameters $F_0=-0.872$ and $m=0.660$~GeV.}, one on each side of the lattice value $t\approx1.22$~fm. Both formulations reproduce the position of the minimum, $t\approx1.5$~fm, and its depth within the lattice errors, and for $t\gtrsim2.5$~fm the lattice data are compatible with zero within errors. 
A similar behavior was found in the Refined Gribov--Zwanziger model at one loop~\cite{deBrito:2024ffa}, where the Schwinger function obtained from a fit to the same lattice data changes sign at $t\approx1.2$~fm.

Note that the zero is at larger $t$ than for the $\beta=5.70$ fits, since its position depends on the infrared shape of the fitted propagator, which differs between lattices with different spacing and volume. Nevertheless, in both cases the SME reproduces the sign change, and at $\beta=6.0$ also its position.

\section{Discussion} \label{sec:discussion}

We showed that, in the first-order formulation of pure $\mathrm{SU}(N)$ Yang--Mills theory in a linear covariant gauge, the Green's functions of the gauge field are made finite to all orders by multiplicative renormalization, and we checked this explicitly at one loop. This allowed us to construct the SME in first-order form directly, with the counterterms of the second-order theory and no mass counterterm.

Two results concern the renormalization. First, restricting the counterterms to the structures already present in $\mathcal{L}^{(1)}$ is sufficient to all orders: the Green's functions of the gauge field $A_{\mu}^{a}$ are made finite by renormalizing the gauge field, the ghosts and the coupling, while the auxiliary field needs no renormalization. In particular, the non-linear field redefinition of Ref.~\cite{Frenkel:2017xvm} is not needed. Second, the renormalization constants are those of the second-order theory. Since the auxiliary field is not renormalized, integrating it out of the renormalized first-order Lagrangian gives the renormalized second-order one, so the well-known $Z$ factors can be used directly. Power counting makes this natural: the superficial degree of divergence~\eqref{eq:defDD}, $D = 4 - E_A - 2E_F$, shows that an external auxiliary-field leg counts as two gauge-field legs, so the divergences of the first-order theory are a rearrangement of the second-order ones. As a check, the coupling renormalization~\eqref{eq:renZfactors} is gauge independent and reproduces the one-loop coefficient $\beta_0 = 11C_A/3$.

In the screened expansion, the gauge-field propagator $ \langle AA \rangle $ has the same form as in the second-order theory, while the mixed $ \langle  F A \rangle $ and auxiliary-field $ \langle FF \rangle $ propagators inherit a pole at $p^2 = m^2$. It is through them that the screening enters the auxiliary sector. The divergent mass terms cancel without a mass counterterm, so that the expansion has no spurious parameter, as in the second-order case. On the other hand, the minimal approximation (one-loop, three vertices) of the first-order theory does not contain the double-crossed tadpole, and it therefore coincides with the screened Dyson--Schwinger expansion of Ref.~\cite{Siringo:2022hmf}. As a consequence, $\Delta^{-1}(0) = \alpha m^2/4$ instead of $5\alpha m^2/8$, and the gluon function becomes $F^{(1)}(s) = F^{(2)}(s) - 3/(8s)$, while the ghost function $G(s)$ is the same in both formulations.

We showed that the self-energies of the auxiliary field do not contribute to $\Delta^{-1}(0)$, to all orders of the expansion: Lorentz covariance forces the mixing between $A^a_\mu$ and $F^a_{\mu\nu}$ to be proportional to the momentum, so it vanishes at zero momentum.
This allows one to ignore an entire class of diagrams when computing the propagator at zero momentum. The mass is generated by the graphs with external gauge-field legs, where the auxiliary field appears only in the loops.
In addition, graphs with external auxiliary-field legs have no mass divergence, even at nonvanishing momentum (Table~\ref{tab:poldiv}), so their crossed counterparts are not needed for the cancellation of the mass divergences.
Omitting them would define an even smaller truncation of the SME than the minimal approximation, with practically the same poles of the gluon propagator and the same zero of the Schwinger function.\footnote{Omitting them changes the fitted parameters, with $m=0.860$~GeV instead of $0.973$~GeV, but the poles of the gluon propagator, $p_M = M \pm i\gamma$ with $M=0.665$~GeV and $\gamma=0.477$~GeV, differ from those of the full minimal approximation, Eq.~\eqref{eq:resultspole}, by less than $3\%$, and the zero of the Schwinger function stays at $t\approx0.90$~fm.}
They are nevertheless part of the minimal approximation, which we used here. It is worth noting that they contribute to the finite part of the gluon self-energy, in particular to the term $13\alpha p^2/18$ in Eq.~\eqref{eq:totalgluon}.

Although the two formulations give quite different values of $m$ [cf.~Eqs.~\eqref{eq:FOpar} and~\eqref{eq:SOpar}], they describe the lattice data equally well, and the gauge-independent poles of the gluon propagator, Eq.~\eqref{eq:resultspole}, are close. Within the accuracy of the one-loop approximation, the two formulations also give the same propagator at zero momentum, $\Delta(0)\approx10$~GeV$^{-2}$ in the normalization of the data~\cite{Bogolubsky:2009dc}. This is expected, since $m$ is not a physical mass but the scale around which the expansion is organized.

We also found that the Schwinger function of the gluon propagator becomes negative in both formulations, which shows that the gluon propagator violates reflection positivity. For the data at $\beta=6.0$, where the lattice Schwinger function is available, the zero is at $t\approx1.2$~fm, in agreement with the lattice (Fig.~\ref{fig:schwinger}) and with the value $t\simeq1.14$~fm found by Siringo and Comitini in the second-order formulation~\cite{Siringo:2018uho}.
Moreover, by using the bare lattice coupling $g_0^2 = 6/\beta$, the Taylor coupling follows from the fits of the dressing functions without any further parameter, and it agrees with the lattice data~\cite{Bogolubsky:2009dc} up to $q\approx1.5$~GeV (Fig.~\ref{fig:IRcoupling}). At low momenta it vanishes as $q^2$, in agreement with the decoupling behavior found on the lattice.

The main limitation of these results is the one-loop truncation. The small deviations of the two dressing functions add up in the coupling near its maximum. Above $q \approx 1.5$~GeV the one-loop coupling decreases faster than the lattice data, since the logarithms are not resummed. This can be addressed by the renormalization-group improvement of the expansion~\cite{Comitini:2020ozt} and by going beyond the minimal approximation.

The natural next step is the two-loop calculation. There the first-order formulation can show its practical advantage: since all vertices are cubic and the $FAA$ vertex does not depend on the momentum, each graph is simpler than its second-order counterpart, although the mixed propagator $\langle FA\rangle$ increases the number of diagrams. At the same time, the graphs with external auxiliary-field legs can again be discarded at zero momentum, and our one-loop results suggest that their crossed counterparts may also be omitted at nonzero momentum, a simplification that remains to be tested at higher loop order. 
Finally, the first-order Einstein--Hilbert theory has the same cubic structure~\cite{Brandt:2020vre,Brandt:2025lkd,Martins-Filho:2026qmk}. Following Feynman's strategy, the work was done first with the Yang--Mills theory; the corresponding expressions for gravitation are currently being worked out.

\begin{acknowledgments}
We thank J. Frenkel and F. T. Brandt for reading the manuscript and for useful comments.
This study was financed, in part, by the S\~ao Paulo Research Foundation (FAPESP), Brasil, grant nos.~2025/16156-7 (S.M.-F.), 2018/25225-9 (G.K.) and 2021/14335-0 (G.K.), and by Conselho Nacional de Desenvolvimento Cient\'{\i}fico e Tecnol\'ogico (CNPq), grant no.~313254/2025-7 (G.K.). 
\end{acknowledgments}

\appendix
\section{Feynman rules}\label{sec:FR}
In this Appendix we give the Feynman rules used to compute the one-loop diagrams. We first consider the first-order Yang--Mills theory, and then the screened massive expansion.

\subsection{First-order Yang--Mills theory}
The bilinear part of the action is
\begin{equation}\label{eq:bilPOS}
    S^{(1)}_{\text{bilinear}} = \frac{1}{2} \int d^{4}x d^{4} y  \begin{bmatrix}
        A^{a   \mu} (x)& {{F}}^{a   \alpha \beta}(x)
    \end{bmatrix}
    {M}^{a}_{\mu \alpha \beta } {}^{b}_{\nu \lambda \sigma}(x-y)
    \begin{bmatrix}
        A^{b   \nu}(y) \\ {{F}}^{b   \lambda \sigma} (y)
    \end{bmatrix},
\end{equation}
where
\begin{equation}\label{eq:matrixbilYM}
    {M}^{a}_{\mu \alpha \beta } {}^{b}_{\nu \lambda \sigma}(x-y)= \delta^{ab} \delta (x-y) \begin{pmatrix}
        A_{\mu \nu} &
            B_{\mu \lambda \sigma }\\
        C_{\alpha \beta \nu }& D_{\alpha \beta \lambda \sigma }
    \end{pmatrix}
\end{equation}
with
\begin{subequations}\label{eq:defM}
        \begin{equation}\label{eq:defAYM1}
            A_{\mu \nu} = \frac{1}{\xi} \partial_{\mu} \partial_{\nu},
        \end{equation}
        \begin{equation}\label{eq:defBYM1}
            B_{\mu \lambda \sigma } = - \frac{\partial_{\lambda } \eta_{\sigma \mu} - \partial_{\sigma} \eta_{\lambda \mu}}{2},
        \end{equation}
    \begin{equation}\label{eq:defCYM1}
            C_{\alpha \beta \nu } = \frac{\partial_{\alpha } \eta_{\beta \nu} - \partial_{\beta} \eta_{ \alpha \nu}}{2},
        \end{equation}
        \begin{equation}\label{eq:defDYM1}
            D_{\alpha \beta \lambda \sigma} =  \frac{1}{2} I_{\alpha \beta \lambda \sigma} \equiv  \frac{\eta_{\alpha \lambda} \eta_{\beta \sigma} - \eta_{\alpha \sigma} \eta_{\beta \lambda} }{4}.
        \end{equation}
    \end{subequations}
In momentum space ($ \partial \to ip$), these elements become
\begin{subequations}\label{eq:defMp}
        \begin{equation}\label{eq:defAYM1p}
            \tilde{A}_{\mu \nu} =  -\frac{1}{\xi} p_{\mu} p_{\nu},
        \end{equation}
        \begin{equation}\label{eq:defBYM1p}
            \tilde{B}_{\mu \lambda \sigma } = - i\frac{p_{\lambda } \eta_{\sigma \mu} - p_{\sigma} \eta_{\lambda \mu}}{2},
        \end{equation}
    \begin{equation}\label{eq:defCYM1p}
        \tilde{C}_{\alpha \beta \nu } = i\frac{p_{\alpha } \eta_{\beta \nu} - p_{\beta} \eta_{ \alpha \nu}}{2}, 
        \end{equation}
        \begin{equation}\label{eq:defDYM1p}
            \tilde{D}_{\alpha \beta \lambda \sigma} =  \frac{1}{2} I_{\alpha \beta \lambda \sigma}.
        \end{equation}
    \end{subequations}

The propagators are the elements of the inverse of $M$ multiplied by $i$ (recall that the Feynman rules are obtained from $iS$), 
\begin{equation}\label{eq:invMYM1}
   i(\tilde{M}^{-1}){}^{a}_{\mu \alpha \beta } {}^{b}_{\nu \lambda \sigma}(p)=
        \begin{pmatrix}
             \langle A_{\mu}^{a}  (-p) A_{\nu}^{b} (p)   \rangle &  \langle A_{\mu}^{a} (-p) {{F}}^{b}_{\lambda \sigma} (p)  \rangle \\   \langle {{F}}^{a}_{\alpha \beta} (-p) A^{b}_{\nu}  (p) \rangle &  \langle {{F}}^{a}_{\alpha \beta} (-p) {{F}}^{b}_{\lambda \sigma} (p)  \rangle
        \end{pmatrix}.
    \end{equation}

The inverse of a block matrix is
\begin{equation}\label{eq:invMbloco}
        \begin{pmatrix}
            A & B \\ C & D
        \end{pmatrix}^{-1} = \begin{pmatrix}
            X^{-1}& -X^{-1} B D^{-1} \\ - D^{-1} C X^{-1} & D^{-1} + D^{-1} C X^{-1} B D^{-1}
        \end{pmatrix},
\end{equation}
where $ X =A - B D^{-1} C$ is the Schur complement.
Applying this identity to $\tilde{M}(p)$, we obtain
\begin{equation}\label{eq:invMYM11}
       i(\tilde{M}^{-1}){}^{a}_{\mu \alpha \beta } {}^{b}_{\nu \lambda \sigma}(p)=
         \begin{pmatrix}
             \Delta_{0}^{ab} {}_{\mu \nu}  (p) & \dfrac{\delta^{ab}}{p^2}  Q_{\mu \ \lambda \sigma } (p)\\[2ex] \dfrac{\delta^{ab}}{p^2}Q_{\nu \ \alpha \beta} (-p) & 2i \delta^{ab}\left(I_{\alpha \beta \lambda \sigma} +  \dfrac{1}{p^2}L_{\alpha \beta \lambda \sigma} (p)\right)
        \end{pmatrix},
\end{equation}
where
\begin{equation}\label{eq:defQYM}
        Q_{\mu \lambda \sigma} (p) \equiv - (p_{\lambda } \eta_{\sigma \mu} - p_{\sigma} \eta_{\lambda \mu}) 
\end{equation}
and
\begin{equation}\label{eq:defLYM}
        L_{\alpha \beta \lambda \sigma} (p) = - \frac{1}{2}\left(p_{\alpha }
   p_{\lambda } \eta_{\beta \sigma
   }-p_{\beta } p_{\lambda }
   \eta_{\alpha \sigma }-p_{\alpha }
   p_{\sigma } \eta_{\beta \lambda
   }+p_{\beta } p_{\sigma }
   \eta_{\alpha \lambda }\right).
\end{equation}
From Eqs.~\eqref{eq:invMYM1} and~\eqref{eq:invMYM11} we obtain the following propagators (the ghost propagator is also included):
\begin{subequations}\label{eq:FR1orderYM1}
\begin{align}
    \label{fig:FRpg1}
    \vcenter{\hbox{\includegraphics[scale=0.5]{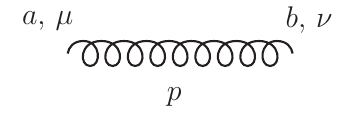}}}& \quad
    - \frac{i}{p^{2}} {\left ( \eta_{\mu \nu} - (1- \xi ) \frac{p_{\mu} p_{\nu}}{p^{2}}\right )} \delta^{ab}, \\ 
    \label{fig:FRpg2}
    \vcenter{\hbox{\includegraphics[scale=0.5]{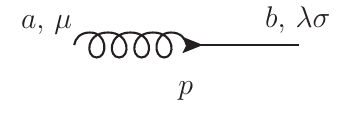}}}& \quad \quad
- \frac{p_{\lambda } \eta_{\sigma \mu} - p_{\sigma} \eta_{\lambda \mu}}{p^{2}}\delta^{ab} , \\
    \label{fig:FRpg3}
    \vcenter{\hbox{\includegraphics[scale=0.5]{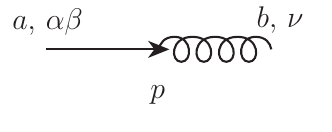}}}& \quad \quad
\frac{p_{\alpha } \eta_{\beta \nu} - p_{\beta} \eta_{\alpha \nu}}{p^{2}}\delta^{ab} ,\\
    \label{fig:FRpg4}
    \vcenter{\hbox{\includegraphics[scale=0.5]{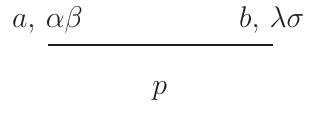}}}& \quad \quad
    2 i  \left[ I_{\alpha \beta \lambda \sigma} + \frac{1}{p^{2}}  L_{\alpha \beta \lambda \sigma}  (p)\right] \delta^{ab},\\
    \label{fig:FRpgh}
    \vcenter{\hbox{\includegraphics[scale=0.5]{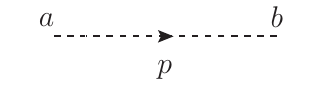}}} & \quad \quad  \quad \quad \qquad
\frac{i}{p^{2}}  \delta^{ab},
\end{align}
\end{subequations}
where the solid lines denote the auxiliary field, the curly lines the gauge field and the dotted lines the ghost. The vertices are
\begin{subequations}\label{eq:vertYM1}
\begin{align}
    \label{fig:FRFAAdiag}
     \vcenter{\hbox{\includegraphics[scale=0.65]{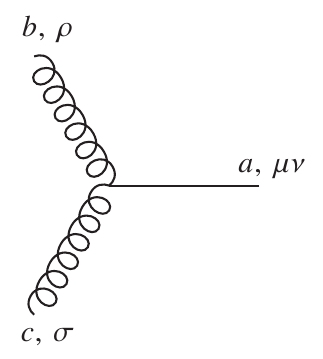}}} &
    \qquad -igf^{abc} I_{\mu \nu \rho \sigma }
    ,\\
    \label{fig:FRcAc}
    \vcenter{\hbox{\includegraphics[scale=0.65]{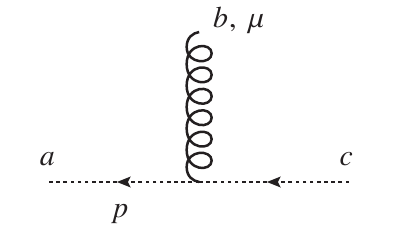}}} &
    \qquad gf^{abc} p_{\mu}.
\end{align}
\end{subequations}

\subsection{Counterterms}
The counterterms in the first-order Yang--Mills theory are given by:
\begin{subequations}\label{eq:CTrules}
\begin{align}
    \label{fig:CTFA}
    \vcenter{\hbox{\includegraphics[scale=0.65]{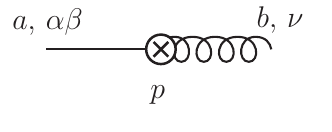}}} &
    \qquad \frac{1}{2}\delta Z_{{{F}}A}\delta^{ab}\left(\eta_{\alpha\nu}p_{\beta}-\eta_{\beta\nu}p_{\alpha}\right)
        ,\\
    \label{fig:CTcc}
    \vcenter{\hbox{\includegraphics[scale=0.65]{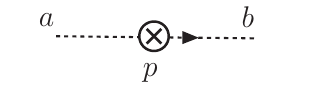}}} &
    \qquad i\delta\widetilde{Z}_{3}\delta^{ab}p^{2}
    ,\\
    \label{fig:CTFAA}
    \vcenter{\hbox{\includegraphics[scale=0.65]{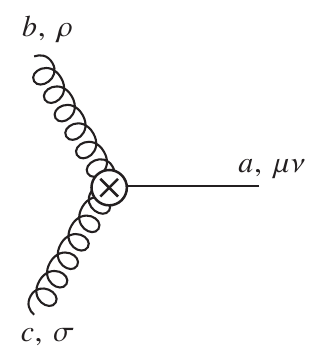}}} &
    \qquad - i\delta Z_{{{F}}AA}gf^{abc} I_{\mu \nu \rho \sigma }
,\\
    \label{fig:CTcAc}
    \vcenter{\hbox{\includegraphics[scale=0.65]{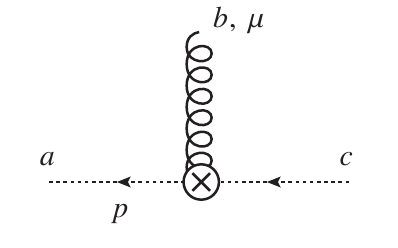}}} &
    \qquad \delta\widetilde{Z}_{1}gf^{abc} p_{\mu}.
\end{align}
\end{subequations}
The counterterm vertices are denoted by $\otimes$, to distinguish them from the insertions of the two-point vertex $m^{2}t_{\mu\nu}$ of the screened expansion.

In the Landau gauge, and in terms of $\alpha=3C_{A}g^{2}/(16\pi^{2})$,
\begin{equation}\label{eq:deltaZLandau}
    \delta Z_{{{F}}A}=\frac{13\alpha}{36\epsilon},\qquad
    \delta Z_{{{F}}AA}=\frac{\alpha}{9\epsilon},\qquad
    \delta\widetilde{Z}_{3}=\frac{\alpha}{4\epsilon},\qquad
    \delta\widetilde{Z}_{1}=0,
\end{equation}
which agree with Eq.~\eqref{eq:55}, since $2\delta Z_{{{F}}A}=\delta Z_{A}=13\alpha/(18\epsilon)$.

\subsection{Screened massive expansion}
The propagators above are the unscreened ($m\to0$) tree-level propagators of the
first-order theory used in Sec.~\ref{sec:renorm}. Replacing $p^2\to
p^2-m^2$ in the denominators of the transverse parts gives the screened propagators~\eqref{eq:FRpropYM1} of Sec.~\ref{sec:screened}. The vertices are the same, with the addition of the two-point vertex from $-\Delta\mathcal{L}$:
\begin{equation}
    \label{fig:FRSME}
    \vcenter{\hbox{\includegraphics[scale=0.65]{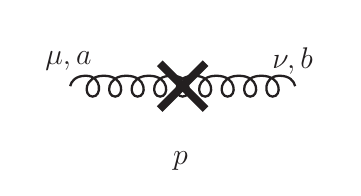}}} \quad \quad
    -  i m^{2} \delta^{ab} t_{\mu \nu} (p) .
\end{equation}

\section{Slavnov--Taylor identities}\label{sec:STid}

In the first-order theory, the source term can be extended to
\begin{equation}\label{eq:sourceofSMextended1}
    j^{a \mu} A_{\mu}^{a} + J^{a \mu \nu} {{F}}^{a}_{\mu \nu} +  i( \bar{\eta}^{a} c^{a} - \bar{c}^{a} \eta^{a} ) + K^{a \mu} D_{\mu}^{ab} c^{b} + K^{a \mu \nu} g f^{abc} {{F}}^{b}_{\mu \nu} c^{c} + K^{a}  \frac{g}{2} f^{abc} c^{b} c^{c},
\end{equation}
which leads to the master equation~\cite{Zinn-Justin:1974ggz, Frenkel:2017xvm}
\begin{equation}\label{eq:MEofSTid1sm}
    \int d^{4}x \left  (
        \frac{\delta_{R} \Gamma'}{\delta A_{\mu}^{a}} \frac{\delta_{L} \Gamma'}{\delta K^{a \mu}} +
        \frac{\delta_{R} \Gamma'}{\delta  {{F}}_{\mu \nu }^{a}} \frac{\delta_{L} \Gamma'}{\delta K^{a \mu \nu }} +
        \frac{\delta_{R} \Gamma' }{\delta c^{a}} \frac{\delta_{L} \Gamma' }{\delta K^{a}}
    \right) =0.
\end{equation}
It follows from the invariance of the action of Eq.~\eqref{eq:lagYM1-main} under the BRST transformations~\eqref{eq:BRSTvar}. 
Here $ \Gamma' $ is the effective action without the gauge-fixing term.

The Slavnov--Taylor identities of the first-order formulation are obtained by taking functional derivatives of this master equation.
For instance, from Eq.~\eqref{eq:MEofSTid1sm} we find
\begin{subequations}\label{eq:STof1}
    \begin{align}\label{eq:transfa}
        \partial_{\mu} \frac{\delta^{2} \Gamma'}{\delta A_{\mu}^{a} \delta {A}_{\nu}^{b} } ={}&0, \\ \label{eq:transfaF}
        \partial_{\mu} \frac{\delta^{2} \Gamma'}{\delta A_{\mu}^{a} \delta {{F}}_{\pi \tau}^{b} } ={}&0, 
    \end{align}
\end{subequations}
which show that the two-point functions are transverse with respect to the gauge-field index.

The Slavnov--Taylor identities also constrain the counterterms. They imply the following relations between the renormalization factors:
\begin{equation}\label{eq:STwithZ}
    \frac{Z_{1}}{Z_{3}} = \frac{Z_{4}}{Z_{1}} = \frac{\widetilde{Z}_{1}}{\widetilde{Z}_{3}} = \frac{Z_{{{F}}AA}}{Z_{{{F}}A}}.
\end{equation}
As shown in Sec.~\ref{sec:renorm}, these relations are satisfied by the renormalization factors of Eqs.~\eqref{eq:thefactorsZ} and~\eqref{eq:solZ}. This confirms that the renormalization procedure is consistent with the BRST invariance of the theory.

\section{One-loop massless diagrams} \label{sec:OneLoop}
In this Appendix we give the divergent parts of the Green's functions used in Sec.~\ref{sec:renorm}. The calculations were done with Package-X~\cite{Patel:2015tea}, using dimensional regularization in $4 - 2 \epsilon$ dimensions. 
The divergent parts of the two-point functions of the first-order Yang--Mills theory were computed in Refs.~\cite{Brandt:2015nxa, Frenkel:2017xvm}. We have computed them again with our conventions, for completeness, and obtained the results of Eq.~\eqref{eq:twopointdiv}.

\subsection{Three-point functions} \label{sec:3point}

The divergent parts of the diagrams of Figs.~\ref{fig:FAA1loop}(a)--(d) are
\begin{subequations}\label{eq:fig2}
    \begin{align}\label{eq:fig2a}
        \Gamma_{FAA}^{(a)} ={}&- g^{3} C_{A} f^{abc} \frac{1}{16 \pi^{2} \epsilon } \frac{\xi }{4 }I_{\mu \nu \alpha \beta}, \\
        \Gamma_{FAA}^{(b)} ={}&+g^{3} C_{A} f^{abc } \frac{1}{16 \pi^{2} \epsilon } \frac{1}{4 }I_{\mu \nu \alpha \beta} ,\\
        \Gamma_{FAA}^{(c)} = \Gamma_{FAA}^{(d)} ={}&-g^{3} C_{A} f^{abc} \frac{1}{16 \pi^{2} \epsilon } \frac{\xi  }{8}I_{\mu \nu \alpha \beta}.
    \end{align}
\end{subequations}
The diagrams (c) and (d) are related by the exchange of the legs $k_{2}$ and $k_{3}$. The sum of all diagrams gives Eq.~\eqref{eq:dFAA}.

The divergent parts of the $AAA$ diagrams of Fig.~\ref{fig:AAA} are
\begin{subequations}\label{eq:fig3}
    \begin{align}\label{eq:fig3a}
        \Gamma_{AAA}^{(a)} ={}&
\frac{i g^3 C_A}{8}
\left[
  (k_{2}+k_{3})^{\rho} \eta^{\mu\nu}
- k_{2}^{\mu} \eta^{\rho\nu}
- k_{3}^{\nu} \eta^{\mu\rho}
\right], \\
        \Gamma_{AAA}^{(b)} ={}&
\frac{i g^3 C_A}{12}
\Big[
 -\big((3\xi+2)k_{2}^{\mu} + k_{3}^{\mu}\big)\eta^{\nu\rho}
 + \big(k_{2}^{\nu} - k_{3}^{\nu}\big)\eta^{\mu\rho}
 + \big((3\xi-2)k_{2}^{\rho} - 4k_{3}^{\rho}\big)\eta^{\mu\nu}
\Big], \\
        \Gamma_{AAA}^{(c)} ={}&
\frac{i g^3 C_A}{12}
\Big[
 -\big((3\xi+2) k_{2}^{\mu} + 4k_{3}^{\mu}\big) \eta^{\nu\rho}
 -\big(2k_{2}^{\nu} + k_{3}^{\nu}\big) \eta^{\mu\rho}
 +\big((3\xi+1) k_{2}^{\rho} - k_{3}^{\rho}\big) \eta^{\mu\nu}
\Big],
        \\
        \Gamma_{AAA}^{(d)} ={}&
\frac{i g^3 C_A}{12}
\Big[
 -\big((3\xi+2) k_{2}^{\nu} + (3\xi+1) k_{3}^{\nu}\big) \eta^{\mu\rho}
 +\big(k_{2}^{\mu} + 2k_{3}^{\mu}\big) \eta^{\nu\rho}
 +\big((3\xi-2) k_{2}^{\rho} + (3\xi+2) k_{3}^{\rho}\big) \eta^{\mu\nu}
\Big],
\\
        \Gamma_{AAA}^{(e)} ={}&
-\frac{i g^3 C_A}{24}
\Big[
 \big(k_{2}^{\rho} - k_{3}^{\rho}\big)\eta^{\mu\nu}
 - \big(2k_{2}^{\nu} + k_{3}^{\nu}\big)\eta^{\mu\rho}
 + \big(k_{2}^{\mu} + 2k_{3}^{\mu}\big)\eta^{\nu\rho}
\Big], \\
        \Gamma_{AAA}^{(f)} ={}&
-\frac{i g^3 C_A}{24}
\Big[
 \big(k_{2}^{\rho} + 2k_{3}^{\rho}\big)\eta^{\mu\nu}
 + \big(k_{2}^{\nu} - k_{3}^{\nu}\big)\eta^{\mu\rho}
 - \big(2k_{2}^{\mu} + k_{3}^{\mu}\big)\eta^{\nu\rho}
\Big],
    \end{align}
\end{subequations}
where we have omitted the factor $ f^{abc} /16\pi^2 \epsilon$.
Summing all diagrams, including the permutations $(k_{2},\nu)\leftrightarrow(k_{3},\rho)$ of (a)--(d), which enter with a minus sign because of the color factor $f^{abc}$, we obtain Eq.~\eqref{eq:divAA}.

\section{Effective self-energy in the first-order formulation}\label{sec:effgauge}

In a theory where the bilinear operator is not diagonal, the sum of the one-particle-irreducible diagrams
with two external $A$ legs is not the quantity whose zero gives the pole of the
gauge-field propagator. Here we make this explicit and show which combination of diagrams enters the dressed propagator.

We write the fields of the first-order theory as
$\bm{\Phi} = (A_{\mu}^{a}, {{F}}_{\alpha\beta}^{a})^{T}$. The quadratic part of
the gauge-fixed action defines the matrix
\begin{equation}\label{eq:appHessian}
    \mathbf{H} \equiv
    \begin{pmatrix}
        \mathbf{A} & \mathbf{Q}_{L} \\
        \mathbf{Q}_{R} & \mathbf{D}
    \end{pmatrix}
    =
    \begin{pmatrix}
        \dfrac{\delta^{2} S}{\delta A \delta A} &
        \dfrac{\delta^{2} S}{\delta A \delta {{F}}} \\[2ex]
        \dfrac{\delta^{2} S}{\delta {{F}} \delta A} &
        \dfrac{\delta^{2} S}{\delta {{F}} \delta {{F}}}
    \end{pmatrix},
\end{equation}
where we suppress the indices and denote tensors by bold symbols. The off-diagonal blocks
$\mathbf{Q}_{L}$ and $\mathbf{Q}_{R}$ do not vanish, which is the characteristic feature of the
first-order formulation.

The full propagator matrix $\mathbf{G}$ is obtained by adding to $\mathbf{H}$ the matrix of
one-particle-irreducible two-point functions,
\begin{equation}\label{eq:appfull}
    \mathbf{G}^{-1} = \mathbf{H} + \bm{\Pi},
    \qquad
    \bm{\Pi} =
    \begin{pmatrix}
        \bm{\Pi}_{AA} & \bm{\Pi}_{A{{F}}} \\
        \bm{\Pi}_{{{F}}A} & \bm{\Pi}_{{{F}}{{F}}}
    \end{pmatrix}.
\end{equation}
The entries of $\bm{\Pi}$ are the usual self-energies obtained from the Feynman rules, one block for each
choice of external legs. We call them \emph{partial self-energies}. The gauge-field
propagator is the $AA$ entry of $\mathbf{G}$. By the block inversion~\eqref{eq:invMbloco}, its inverse is the Schur complement
\begin{equation}\label{eq:appSchurfull}
    [\mathbf{G}_{AA}]^{-1} = \mathbf{A}+\bm{\Pi}_{AA} - (\mathbf{Q}_{L}+\bm{\Pi}_{A{{F}}})(\mathbf{D}+\bm{\Pi}_{{{F}}{{F}}})^{-1}(\mathbf{Q}_{R}+\bm{\Pi}_{{{F}}A}).
\end{equation}
At tree level this is
\begin{equation}\label{eq:appSchur}
    \mathbf{X} = \mathbf{A} - \mathbf{Q}_{L}\mathbf{D}^{-1}\mathbf{Q}_{R},
\end{equation}
so already at tree level the
gauge-field propagator involves the auxiliary sector.

The quantity that plays the role of the self-energy of the gauge field is therefore the \emph{effective self-energy}, defined by
\begin{equation}\label{eq:appproper}
    [\mathbf{G}_{AA}]^{-1} \equiv \mathbf{X}+\bm{\Pi}_{\text{eff}} .
\end{equation}
Expanding Eq.~\eqref{eq:appSchurfull} to first order in $\bm{\Pi}$, we obtain
\begin{equation}\label{eq:appeff}
    \bm{\Pi}_{\text{eff}} =
    \bm{\Pi}_{AA}
    - \bm{\Pi}_{A{{F}}}\mathbf{D}^{-1}\mathbf{Q}_{R}
    - \mathbf{Q}_{L}\mathbf{D}^{-1}\bm{\Pi}_{{{F}}A}
    + \mathbf{Q}_{L}\mathbf{D}^{-1}\bm{\Pi}_{{{F}}{{F}}}
      \mathbf{D}^{-1}\mathbf{Q}_{R} .
\end{equation}
It is $\bm{\Pi}_{\text{eff}}$, and not $\bm{\Pi}_{AA}$, that enters the
dressed propagator~\eqref{eq:dressed}, and this combination coincides with the gluon
self-energy of the second-order Yang--Mills theory. 

In the screened massive theory, the divergent mass terms described in Sec.~\ref{sec:double} appear only in $\bm{\Pi}_{AA}$, where they cancel against the corresponding crossed graphs. The graphs with external auxiliary-field legs, (d) and (e) of Fig.~\ref{fig:doubleexp}, have no mass divergence. They still contribute to the finite part of $\bm{\Pi}_{\text{eff}}$, so they cannot be discarded even when only the gluon propagator is of interest. At zero external momentum, however, $\mathbf{Q}_{L}$ and $\mathbf{Q}_{R}$ vanish, and every term of $\bm{\Pi}_{\text{eff}}$ that contains the auxiliary-field block is multiplied by the mixing between $A$ and $F$, which is proportional to the external momentum. Therefore only $\bm{\Pi}_{AA}$ contributes to $\Delta^{-1}(0)$, although the auxiliary field still enters it through the internal lines of the loops.

\section{One-loop massive diagrams}\label{sec:OLMD}
In this Appendix we give more details of the results of Sec.~\ref{sec:screened}.

\subsection{Gluon effective self-energy graphs}
The finite parts of the diagrams of Figs.~\ref{fig:doubleexp}(a)--(e) are
\begin{subequations}\label{eq:appfin}
\begin{align}
    \Pi_{(a)}^{\mathrm{fin}} &= \frac{\alpha p^2}{36}
        \left(\frac{8}{3} - \log s\right), \label{eq:appfina} \\[1ex]
    \Pi_{(b)}^{\mathrm{fin}} &= -\frac{\alpha p^2}{6}
        \left(1 + \frac{5}{s} + \frac{4+s}{2s}L_{1}(s)\right), \label{eq:appfinb} \\[1ex]
    \Pi_{(c)}^{\mathrm{fin}} &= \frac{\alpha p^2}{36}
    \left(\frac{14s^{2}-75s+3}{3s^{2}} + \frac{2s-1}{s}L_{0}(s)
        + \frac{2s^{2}+5s-12}{s}L_{1}(s)\right), \label{eq:appfinc} \\[1ex]
    \Pi_{(d)}^{\mathrm{fin}} &= \frac{\alpha p^2}{6}
        \left(5 - \frac{1}{s} + L_{0}(s) + (s+4)L_{1}(s)\right), \label{eq:appfind} \\[1ex]
    \Pi_{(e)}^{\mathrm{fin}} &=
    \frac{\alpha p^{2} }{36}
  \left(9 - \frac{2}{s} + \frac{s^{2}}{2}\log s
  - (s-2)L_{0}(s) - \frac{s^{2}-16}{2}L_{1}(s)\right)
  .
        \label{eq:appfine}
\end{align}
\end{subequations}
Their sum is Eq.~\eqref{eq:sumPi}.

The crossed diagrams of Figs.~\ref{fig:doubleexp}(f)--(k) are obtained from the uncrossed ones with Eq.~\eqref{eq:derivativetrick}. For the terms of the form $p^{2}h(s)$ this gives 
\begin{subequations}\label{eq:appfin2}
\begin{align}
    \Pi_{(f)}^{\mathrm{fin}} +
    \Pi_{(g)}^{\mathrm{fin}}
    &=
    s \frac{\partial \Pi_{(c)}^{\mathrm{fin}}}{\partial s}, \\[1ex]
    \Pi_{(h)}^{\mathrm{fin}} &=
    s \frac{\partial \Pi_{(b)}^{\mathrm{fin}}}{\partial s}, \\[1ex]
    \Pi_{(i)}^{\mathrm{fin}}
    +
    \Pi_{(j)}^{\mathrm{fin}}
                           &=
    s \frac{\partial \Pi_{(d)}^{\mathrm{fin}}}{\partial s}, \\[1ex]
    \Pi_{(k)}^{\mathrm{fin}} &=
    s \frac{\partial \Pi_{(e)}^{\mathrm{fin}}}{\partial s},
\end{align}
\end{subequations}
where the derivatives are taken at fixed $p^{2}$.

\subsection{Cancellation of the mass divergences}
Writing a self-energy diagram as
\begin{equation}\label{eq:appparam}
    \tilde{\Pi}_{0} = (A p^{2} + B m^{2}) \Lambda_{\epsilon}(\mu)
          + m^{2} f(s),
\end{equation}
the relation~\eqref{eq:derivativetrick} gives for its crossed counterpart
\begin{equation}\label{eq:appcrossed}
    \tilde{\Pi}_{\times} = -m^{2}\frac{\partial \tilde{\Pi}_0}{\partial m^{2}}
    = -  B m^{2}\Lambda_{\epsilon}(\mu) 
      + \left(A p^{2} + B m^{2}\right)
      + m^{2}\left[s f'(s) - f(s)\right],
\end{equation}
where we used $\partial \Lambda_{\epsilon}/\partial m^{2} = -1/m^{2}$ and
$\partial s/\partial m^{2} = -s/m^{2}$ at fixed $p^{2}$. The first term shows that the
divergence of the crossed graph is exactly minus the mass divergence of the
uncrossed one, while the divergence proportional to $A p^{2}$ does not depend on $m$ and is not changed. This is the mechanism of the
cancellation discussed in Sec.~\ref{sec:screened}. The second and third terms of
Eq.~\eqref{eq:appcrossed} are finite and contribute to the finite part of the total self-energy $ \tilde{\Pi}= \tilde{\Pi}_0+\tilde{\Pi}_\times$, which is
\begin{equation}\label{eq:apptotal}
    \tilde{\Pi}^{\mathrm{fin}} = A p^{2} + B m^{2} + p^{2} f'(s).
\end{equation}

\subsection{The functions $F^{(1)}$, $F^{(2)}$ and $G$}

The function $G(s)$ appears in Eq.~\eqref{eq:totalghost}, and it is the same function found in the second-order formulation~\cite{Siringo:2015wtx}. 
The function $ F^{(1)} (s)$ appears in Eq.~\eqref{eq:totalgluon}, and it is related to the function $F^{(2)} (s)$ of Ref.~\cite{Siringo:2015wtx} by
\begin{equation}\label{eq:reltFF}
    F^{(1)} (s) = F^{(2)} (s) - \frac{3}{8s}.
\end{equation}

The explicit forms of these functions are~\cite{Siringo:2015wtx}
\begin{subequations}\label{eq:appFG}
    \begin{align}
        F^{(2)} (s) &= \frac{5}{8s} + \frac{1}{72}\left[L_{a}(s) + L_{b}(s) + L_{c}(s)
                + R_{a}(s) + R_{b}(s) + R_{c}(s)\right], \\
        G(s) &= \frac{1}{12}\left[L_{g}(s) + R_{g}(s)\right],
    \end{align}
\end{subequations}
where the logarithmic functions $L_{i}$ are
\begin{subequations}\label{eq:appL}
    \begin{align}
        L_{a}(s) &= \frac{3s^{3} - 34s^{2} - 28s - 24}{s}
                    \sqrt{\frac{4+s}{s}}
                    \log\left(\frac{\sqrt{4+s}-\sqrt{s}}{\sqrt{4+s}+\sqrt{s}}\right), \\
        L_{b}(s) &= \frac{2(1+s)^{2}}{s^{3}}\left(3s^{3} - 20s^{2} + 11s - 2\right)
                    \log(1+s), \\
        L_{c}(s) &= \left(2 - 3s^{2}\right)\log s, \\
        L_{g}(s) &= \frac{(1+s)^{2}(2s-1)}{s^{2}}\log(1+s) - 2s\log s,
    \end{align}
\end{subequations}
and the rational functions $R_{i}$ are
\begin{subequations}\label{eq:appR}
    \begin{align}
        R_{a}(s) &= -\frac{4+s}{s}\left(s^{2} - 20s + 12\right), \\
        R_{b}(s) &= \frac{2(1+s)^{2}}{s^{2}}\left(s^{2} - 10s + 1\right), \\
        R_{c}(s) &= \frac{2}{s^{2}} + 2 - s^{2}, \\
        R_{g}(s) &= \frac{1}{s} + 2 .
    \end{align}
\end{subequations}
For small $s$, $F^{(1)}(s)\to 1/(4s)+257/216+(1/36)\log s$ and $G(s)\to5/24$, and for large $s$, $F^{(1)}(s)\to17/18+(13/18)\log s$ and $G(s)\to1/3+(1/4)\log s$.

\bibliography{OPT.bib}
\end{document}